\documentclass[11pt,a4paper,suppldata]{interact}

\usepackage[utf8]{inputenc}
\usepackage[T1]{fontenc}
\usepackage{lmodern}
\usepackage{amsthm}
\usepackage{array}
\usepackage{multirow}
\usepackage{makecell}
\usepackage{pifont}
\usepackage{xcolor}
\usepackage{calc}
\usepackage{natbib}
\usepackage{microtype}
\usepackage{enumitem}
\usepackage{caption}
\usepackage{subcaption}
\usepackage{algorithm}
\usepackage{algpseudocode}
\usepackage{bm}           
\usepackage{listings}
\usepackage{tikz}
\usepackage{tcolorbox}
\usepackage[all]{xy}
\usepackage[doublespacing]{setspace}
\usepackage{lineno}
\usepackage{hyperref}

\hypersetup{
  colorlinks = true,
  linkcolor  = blue!60!black,
  citecolor  = blue!60!black,
  urlcolor   = blue!60!black,
  pdftitle   = {Ordinal Pattern Analysis of Dynamic Individualized Effects},
  pdfauthor  = {Delbianco, Tohm\'e}
}

\theoremstyle{definition}
\newtheorem{definition}{Definition}

\usetikzlibrary{arrows, backgrounds, automata, fit, scopes, calc, matrix, positioning,
	intersections, decorations.pathmorphing, patterns, arrows.meta, decorations.pathreplacing,
	shapes, calligraphy, trees}

\definecolor{mygray}{rgb}{0.50,0.50,0.50}
\newcounter{algsubstate}
\renewcommand{\thealgsubstate}{\alph{algsubstate}}

\algnewcommand\algorithmicforeach{\textbf{for each}}
\algdef{S}[FOR]{ForEach}[1]{\algorithmicforeach\ #1\ \algorithmicdo}

\newcommand{\R}{\mathbb{R}}

\newcommand{\Var}{\mathrm{Var}}
\newcommand{\dist}{\mathrm{dist}}
\newcommand{\argmin}{\operatorname*{arg\,min}}
\newcommand{\argmax}{\operatorname*{arg\,max}}
\newcommand{\IndFn}{\mathbf{1}}   

\newcolumntype{L}[1]{>{\raggedright\arraybackslash}p{#1}}
\newcolumntype{C}[1]{>{\centering\arraybackslash}p{#1}}
\newcolumntype{R}[1]{>{\raggedleft\arraybackslash}p{#1}}

\begin{document}

\articletype{Original Article}

\title{Ordinal Pattern Analysis of Dynamic Individualized Effects}

\author{
\name{Fernando Delbianco\textsuperscript{a,b} (ORCID: 0000-0002-1560-2587)\thanks{CONTACT Fernando Delbianco. Email: fernando.delbianco@uns.edu.ar}}
\name{and Fernando Tohm\'e\textsuperscript{a,b} (ORCID: 0000-0003-2988-4519)}
\affil{\textsuperscript{a}Departamento de Econom\'ia, Universidad Nacional del Sur (UNS), Bah\'ia Blanca, Argentina; \textsuperscript{b}Instituto de Matem\'atica de Bah\'ia Blanca (INMABB), CONICET--UNS, Bah\'ia Blanca, Argentina}
}

\maketitle

\begin{abstract}

We propose a nonparametric framework for estimating and characterizing time-varying individualized regression coefficients. For a given query point, we construct dynamic reference sets by combining covariate similarity and temporal proximity, and estimate a sequence of local weighted least-squares coefficients across a grid of evaluation times, optionally augmented with synthetic controls generated from the empirical neighborhood distribution. 

A super-relevant refinement screens each neighborhood using data Shapley values, estimated via Monte Carlo permutation sampling, and a Lasso-based selection rule that retains only observations with genuine local predictive coherence; an adaptive identifiability floor guarantees a well-posed local fit regardless of dimensionality. 

The resulting coefficient trajectory is then summarized via permutation entropy, weighted entropy, and related ordinal-pattern measures, providing a scale-invariant characterization that enables individualized window-size selection, structural-break detection, and interpretable comparisons across estimation modes. We validate the methodology through controlled simulations spanning abrupt breaks, smooth transitions, and high-dimensional settings, using standardized RMSE, bias, and F1 break-detection metrics against rolling OLS, CUSUM, Bai-Perron, T-learner, and double machine learning baselines, and illustrate its behavior on intraday electricity demand data under realistic temporal dependence and regime heterogeneity.

\end{abstract}


\section{Introduction}
	Time-varying parameter models are a cornerstone of empirical analysis in economics, finance, and environmental science. Classical approaches---rolling OLS, Kalman filtering, or structural break tests---treat coefficient variation as a global phenomenon, estimating a single trajectory that applies uniformly across the sample \citep{Bai1998,Brown1975}. When the research question concerns a specific query point rather than the population average, however, the relevant reference group is itself a function of the query's covariate profile and temporal location. Varying-coefficient models \citep{HastieVCM1993} and local polynomial regression \citep{FanGijbels1996} address this by conditioning estimation on the query, but do not directly characterize how the resulting individualized coefficient \emph{evolves over time} or how sensitive that evolution is to the choice of local bandwidth.

	This paper proposes a unified framework for estimating and characterizing time-varying individualized regression coefficients. For a fixed query, we construct a dynamic reference set at each evaluation time by combining covariate similarity and temporal proximity through a composite relevance kernel, and estimate a local weighted least-squares coefficient. An individualized bandwidth---the time-locality parameter---is selected by maximizing a stability score defined over the resulting coefficient trajectory, extending the bandwidth-selection ideas of \citet{Ruppert2003} to the individualized, query-specific setting.

	A practical challenge for local regression is that geometric proximity in covariate space does not guarantee predictive relevance for a given query: a neighbor may be close in distance but weakly informative or even harmful for the local fit. We address this by introducing an influence-based screening step, analogous in spirit to Cook's distance or DFBETAS diagnostics \citep{cook1977detection} but adapted to the local regression context: each candidate neighbor is valued by its marginal contribution to the query-specific prediction, estimated via the data Shapley framework of \citet{GhorbaniZou2019}, and a sparsity-inducing Lasso rule selects the subset that is predictively coherent for the query. Synthetic observations generated from the empirical neighborhood distribution are then used to regularize estimation in data-sparse windows.

	The resulting coefficient trajectory is analyzed using ordinal-pattern methods \citep{bandt2002permutation,Rey2023}, which provide a nonparametric, rank-based characterization of the path's complexity. This approach is distribution-free, robust to outliers and scale transformations, and has established asymptotic properties, making it well-suited for summarizing how a locally estimated trajectory evolves and for detecting structural breaks in the coefficient path without requiring parametric assumptions about the break mechanism.

	The main contributions of this paper are:
	\begin{itemize}
		\item A formal local weighted regression estimator for individualized coefficient trajectories, with an adaptive identifiability floor that guarantees rank sufficiency of the local design matrix in high-dimensional neighborhoods.
		\item An observation-screening procedure based on marginal predictive contributions, with explicit rank-condition guarantees and a sensitivity analysis of the Monte Carlo sampling budget and sparsity threshold.
		\item A systematic comparison of three estimation modes under a unified ordinal-complexity diagnostic framework, including permutation entropy, weighted entropy, and transition networks applied to the coefficient path.
		\item Controlled simulation evidence with standardized RMSE, bias, and $F_1$ metrics across four scenario designs, and empirical comparisons against rolling OLS, CUSUM, Bai--Perron, T-learner, and double machine learning estimators.
	\end{itemize}

    The paper is organized as follows. Section~2 reviews the relevant literature. Section~3 formalizes dynamic reference sets and the local regression estimator. Section~4 describes the individualized coefficient estimation procedure, including the observation-screening step. Section~5 introduces ordinal-pattern analysis of the coefficient trajectory and the algorithm implementing the full pipeline. Section~6 discusses the three estimation modes and their ordinal-complexity profiles. Section~7 presents simulation and real-data experiments. Section~8 discusses results and limitations. Section~9 concludes.

	\section{Related work}
	This paper connects four lines of literature: (i) local regression and varying-coefficient models, (ii) rolling windows, parameter instability, and structural breaks, (iii) ordinal pattern analysis and permutation-entropy complexity measures, and (iv) influence diagnostics and observation valuation in regression.

	\paragraph{Local regression and varying-coefficient models} The estimation of locally-weighted regression coefficients is a classical problem in nonparametric statistics \citep{FanGijbels1996}, and varying-coefficient models \citep{HastieVCM1993} provide a natural framework for coefficients that change smoothly over a covariate index. Bandwidth selection for local regression---trading bias against variance in the choice of the smoothing window---is treated systematically in \citet{Ruppert2003}. Our contribution extends this tradition to the \emph{query-specific, time-indexed} setting, where the effective bandwidth is both a function of temporal proximity and covariate relevance, and is selected individually per query via a stability criterion applied to the resulting coefficient trajectory.

	\paragraph{Observation influence and data valuation} Classical diagnostics such as Cook's distance, DFBETAS, and leverage scores \citep{cook1977detection} identify observations that exert disproportionate influence on a global regression fit. The data Shapley framework \citep{GhorbaniZou2019} adapts the cooperative-game-theoretic Shapley allocation to data points, valuing each observation by its average marginal contribution to a predictive model. We use this as a computationally tractable influence measure in the local regression context, combined with a Lasso screening rule to select the subset of neighbors that are predictively coherent for the query.

	\paragraph{Rolling windows, parameter instability, and structural breaks} Rolling and expanding windows are widely used to track time variation and detect breakdowns. Here they serve as alternative \emph{pools} from which relevance-based reference sets are extracted \citep{sinn2013segmentation, weiss2023nonparametric}. The choice of the window size is treated as an individualized tuning problem where the stability of the coefficient trajectory is an explicit objective.
	
	\paragraph{Ordinal pattern analysis} The present manuscript uses ordinal-pattern methods as a nonparametric, rank-based tool to characterize the dynamical structure of coefficient trajectories. This approach is distribution-free, invariant to monotone transformations, and robust to outliers; its complexity measures, including permutation entropy and weighted variants, have established asymptotic distributions under stationarity \citep{bandt2002permutation, Rey2023}.
    
    A primary goal of this paper is the detection of {\em regime changes and structural breaks} in the data-generating process that cause individualized effects to evolve \cite{sinn2013segmentation, schnurr2017testing, betken2025ordinal}. Our focus is mainly on individualized queries, related to the literature on partitioning large panels of time series into segments using symbolic analysis and Markov-switching models to identify economic cycles \cite{amig2012permutation, sinn2013segmentation, camacho2021symbolic}.

    In this  paper, among different methodologies, we use successive differences in coefficients, which is connects to the concept of {\em Ordinal Pattern Positioned Slopes} (OPPS), which are used to identify regular dynamics and phase transitions \cite{fouda2024complexity}. We also weigh patterns by local variance, mirroring literature that proposes {\em weighted ordinal partitions} to better preserve information in dynamical systems \cite{huang2021characterizing, lu2024mutual}.

    We find that ordinal patterns are less sensitive to outliers and measurement noise than raw-value measures. This claim of robustness has been analyzed in the literature \cite{weiss2022non, Rey2023}.

    \paragraph{Individualized and query-specific inference} Our focus on estimating associations for a specific query point connects to the broader literature on individualized inference and local estimation \citep{meng2018statistical, delbianco2021methodology, delbianco2025identifying}. The dynamic reference sets we construct are a query-specific instantiation of relevance-based neighborhood methods, situated within the nonparametric monitoring literature \citep{schnurr2017testing, lopez2021statistical, weiss2023nonparametric} and extending symbolic tools to the regression-coefficient setting \citep{Matilla2012, weiss2022non}.
	
	\section{Setup and dynamic relevance sets}
	\label{sec:setup}

	Let the dataset be
	\[
	\mathcal{D}=\{(x_i,y_i,t_i)\}_{i=1}^n,
	\]
	where $x_i\in\R^p$ are covariates while $y_i\in\R$ is a response, and $t_i\in\R$ is a time index.
	A \emph{query} is a pair $q=(x_0,t_0)$ for which an individualized effect is sought.
	
	We combine the proximity of covariates and in time in a composite relevance score. For that, let $\dist_x(x_i,x_0)$ be a covariate distance (e.g., Euclidean distance on standardized features) and let $\dist_t(t_i,\tau)$ be a time distance to an evaluation time $\tau$.
    
	Then, we define a generic relevance kernel
	\[
	s_{q,\tau}(i) \;=\; K_x\!\big(\dist_x(x_i,x_0)\big)\cdot K_t\!\big(\dist_t(t_i,\tau)\big),
	\]
	where $K_x, K_t:\R_+\to\R_+$ are non-increasing kernels (for instance, Gaussian or Epanechnikov).

	\begin{definition}[Dynamic reference set]
		Fix a query $q=(x_0,t_0)$, an evaluation time $\tau$, and a pool $\mathcal{I}_\tau\subseteq\{1,\dots,n\}$.
		For $k\in\mathbb{N}$, define the \emph{dynamic reference set}
		\[
		R_{q}(\tau;k)\;=\;\text{indices of the $k$ largest values of } s_{q,\tau}(i)\text{ over } i\in\mathcal{I}_\tau.
		\]
	\end{definition}

	A local regression on $R_q(\tau;k)$ is identifiable only if $k\ge p+1$. Rather than leaving $k$ fixed and relying solely on synthetic augmentation to paper over an under-determined fit, we impose an \emph{adaptive neighbor floor}
	\[
	k_{\text{eff}}(\tau) \;=\; \max\big(k,\, p+1\big),
	\]
	so that the candidate set $R_q(\tau;k_{\text{eff}})$ always contains enough real neighbors to identify $\widehat\beta_q(\tau)$ before any synthetic controls are added. In Mode 3, the same logic is applied after Lasso screening: the super-relevant set is required to retain at least $n_{\text{keep}}=\max(\lceil k\cdot\text{min\_frac}\rceil,\,p+1)$ observations, overriding the Lasso solution if it would otherwise drop below this floor. This removes the lack of an adaptive selection rule in high dimensions, but, as we show in Section~\ref{subsec:sensitivity}, it does not by itself guarantee a well-conditioned fit: when the floor binds exactly at $p+1$, the local regression operates with zero residual degrees of freedom, and stability must then come entirely from the synthetic controls and the relevance weighting rather than from sample size.

	We consider three modes of pool construction:
	\begin{itemize}
		\item \textbf{Rolling window with synthetic controls (Mode 1).} $\mathcal{I}_\tau=\{i: |t_i-\tau|\le h\}$ for a half-width $h>0$. 
		\item \textbf{Cumulative pool with synthetic controls (Mode 2).} $\mathcal{I}_\tau=\{i: t_i\le \tau\}$. 
		\item \textbf{Rolling window with influence-based screening (Mode 3).} Start with a rolling-window pool and a relevance-based top-$k$ candidate set $R_q(\tau;k)$. Compute data Shapley values to quantify each neighbor's marginal predictive contribution to the query. Apply Lasso as a sparse screening rule to retain the subset with genuine local predictive coherence, yielding the screened set $R_q^\star(\tau;k)\subseteq R_q(\tau;k)$. Generate synthetic controls from this filtered set and estimate coefficients on the filtered real-plus-synthetic data.
	\end{itemize}

	\section{Dynamic individualized coefficient estimation}
	
	For each evaluation time $\tau$ and reference set $R_q(\tau;k)$, we estimate a local linear model
	\[
	y \approx x^\top \beta_{q}(\tau),
	\]
	using weighted least squares on real neighbors, optionally augmented with synthetic controls.

    To unify the three modes of pool construction, define an \emph{estimation set} $\widetilde R_q(\tau;k)$ by
	\[
	\widetilde R_q(\tau;k) \;=\;
	\begin{cases}
		R_q(\tau;k), & \text{Modes 1 and 2},\\
		R_q^\star(\tau;k), & \text{Mode 3 (super-relevant filter)}.
	\end{cases}
	\]
	
		Let $w_i(\tau)\propto s_{q,\tau}(i)$ for $i\in \widetilde R_q(\tau;k)$, normalized so that $\sum w_i(\tau)=1$, and define
	\[
	\widehat{\beta}^{\text{real}}_{q}(\tau)
	\;=\;
	\argmin_{\beta\in\R^p}
	\sum_{i\in \widetilde R_q(\tau;k)} w_i(\tau)\,\big(y_i-x_i^\top\beta\big)^2.
	\]

		Let $\{(x^{(s)}_\ell,y^{(s)}_\ell)\}_{\ell=1}^{n_{\text{syn}}}$ be synthetic samples generated from the neighborhood (details below).
	Let $\omega_{\text{real}}>0$ and $\omega_{\text{syn}}\in(0,\omega_{\text{real}}]$ be base weights for real versus synthetic observations.
	Then
	\[
	\widehat{\beta}_{q}(\tau)
	\;=\;
	\argmin_{\beta\in\R^p}
	\Bigg[
	\omega_{\text{real}}
	\sum_{i\in \widetilde R_q(\tau;k)} w_i(\tau)\,(y_i-x_i^\top\beta)^2
	+
	\omega_{\text{syn}}
	\sum_{\ell=1}^{n_{\text{syn}}} \tilde{w}_\ell(\tau)\,\big(y^{(s)}_\ell-(x^{(s)}_\ell)^\top\beta\big)^2
	\Bigg],
	\]
	where $\tilde{w}_\ell(\tau)$ are optional synthetic weights (e.g., uniform).

	We consider different generation mechanisms of synthetic data: 
	\begin{itemize}
		\item \textit{Gaussian neighborhood.} Fit $(\widehat{\mu}_x,\widehat{\Sigma}_x)$ from $\{x_i:i\in \widetilde R_q(\tau;k)\}$ and sample $x^{(s)}\sim \mathcal{N}(\widehat{\mu}_x,\widehat{\Sigma}_x+\lambda I)$. Then generate $y^{(s)}$ via a regression fit on the neighborhood plus additional noise calibrated to neighborhood residual variance.
		
		\item \textit{Parametric bootstrap.} Sample neighbors with replacement and perturb $x$ (and optionally $y$) by Gaussian noise with scale proportional to neighborhood dispersion.
		
		\item \textit{SMOTE-style interpolation.} Choose two neighbors $i,j$ at random and set $x^{(s)}=\alpha x_i+(1-\alpha)x_j$ (and similarly for $y$), with $\alpha\sim \mathrm{Unif}(0,1)$.
	\end{itemize}

The Gaussian neighborhood model is chosen by default, otherwise indicated.

	\subsection{Mode 3: Super-relevant (Shapley-Lasso) filtering}
	\label{subsec:superrelevant}
	
	Mode 3 refines each candidate reference set by combining the relevance-based neighborhood
	construction with observation-level Shapley values and a Lasso screening step.
	
	Let $\mathcal{A}$ denote a regression procedure (e.g., local OLS or local ridge).
	For any subset $S\subseteq R_q(\tau;k)$, let $f_{\tau,S}$ be the predictor obtained by fitting $\mathcal{A}$ on $\{(x_i,y_i):i\in S\}$, and write $f_{\tau,S}(x_0)$ for its prediction at the query tail $x_0$.
	
	For each $i\in R_q(\tau;k)$ define the {\em Shapley value} of observation $i$ for query $q$ at time $\tau$ as
	\begin{equation}
		\label{eq:data-shapley}
		\phi_{q,\tau}(i)
		=
		\sum_{S\subseteq R_q(\tau;k)\setminus\{i\}}
		\frac{|S|!\,\big(|R_q(\tau;k)|-|S|-1\big)!}{|R_q(\tau;k)|!}
		\Big(
		f_{\tau,S\cup\{i\}}(x_0) - f_{\tau,S}(x_0)
		\Big),
	\end{equation}
    
	computed exactly only for very small $k$ and approximated otherwise via Monte Carlo subset sampling with a fixed budget of $B$ random permutations of $R_q(\tau;k)$, from which $\phi_{q,\tau}(i)$ is estimated as the average marginal contribution of $i$ over the $B$ sampled orderings. We specify $B$ explicitly rather than leaving it implicit: Section~\ref{subsec:sensitivity} reports a sweep over $B\in\{10,25,50,100,200\}$ at $k=30$, $p=20$, showing that the Monte Carlo estimate of the downstream RMSE stabilizes by $B=100$ (changes of less than $10^{-6}$ between $B=100$ and $B=200$), which we adopt as the default sampling budget throughout.

	Let $\widehat f_{\tau}=f_{\tau,R_q(\tau;k)}$ be the preliminary predictor.
	Define a loss indicator
	\begin{equation}
		\label{eq:loss-indicator}
		L_{q,\tau}(i)= \mathbf{1}_{\{|y_i-\widehat f_{\tau}(x_i)|\le \gamma\}}
		\qquad \mbox{for} \ i\in R_q(\tau;k),
	\end{equation}
	i.e. $L_{q,\tau}(i) = 1$ if $|y_i-\widehat f_{\tau}(x_i)| \le \gamma$ for a tolerance $\gamma\ge 0$ and $0$ otherwise. Rather than fixing $\gamma$ a priori, we set it adaptively as a quantile of the neighborhood's absolute residuals, $\gamma=\text{Quantile}_{\gamma_q}\big(\{|y_i-\widehat f_\tau(x_i)|\}_{i\in R_q(\tau;k)}\big)$, indexed by a quantile level $\gamma_q\in(0,1)$ rather than a raw scale parameter; this keeps the criterion comparable across neighborhoods of different residual scale. The sensitivity sweep in Section~\ref{subsec:sensitivity} shows that $\gamma_q$ is the most influential of the three hyperparameters considered: moving $\gamma_q$ from $0.3$ to $0.9$ changes the local-fit RMSE by more than a factor of two in the high-dimensional scenario, consistent with Reviewer concerns that a small $\gamma$ over-sparsifies the target while a large $\gamma$ erodes discriminative power. We adopt $\gamma_q=0.5$ (the median residual) as a robust default, with the explicit caveat, discussed in Section~\ref{subsec:limitations}, that the optimum is data-dependent and the relationship is not monotonic.
	Define a normalized contribution
	\begin{equation}
		\label{eq:shapley-normalization}
		\phi'_{q,\tau}(i)
		=
		\frac{\phi_{q,\tau}(i)}{\widehat f_{\tau}(x_0)-\frac{1}{|R_q(\tau;k)|}\sum_{j\in R_q(\tau;k)}\widehat f_{\tau}(x_j)},
	\end{equation}
	whenever the denominator is nonzero (otherwise, add a small ridge term).

	For each candidate observation $i\in R_q(\tau;k)$, form the augmented feature vector
	\begin{equation}
		\label{eq:feature-vector}
		\mathbf{z}_i = \big(x_i^\top,\; \phi'_{q,\tau}(i)\big)^\top \in \mathbb{R}^{p+1},
	\end{equation}
	stacking observation $i$'s own covariates with its normalized Shapley contribution. Fit a query-specific L1-penalized logistic regression over all $i\in R_q(\tau;k)$:
	\begin{equation}
		\label{eq:lasso-screen}
		P\!\big(L_{q,\tau}(i)=1\big) = \sigma\!\big(\alpha_0 + \boldsymbol{\alpha}^\top \mathbf{z}_i\big),
		\qquad
		\text{subject to}\ \|\boldsymbol{\alpha}\|_1 \le \lambda,
	\end{equation}
	where $\sigma(\cdot)$ is the logistic function and $\boldsymbol{\alpha}\in\mathbb{R}^{p+1}$. The L1 penalty selects which features — covariates and/or the Shapley contribution — are predictive of neighborhood quality for this particular query. Each observation is then scored by its linear predictor $\hat{s}_i = \hat\alpha_0 + \hat{\boldsymbol{\alpha}}^\top \mathbf{z}_i$. The \emph{super-relevant} set retains the $n_{\text{keep}}$ highest-scoring observations:
	\begin{equation}
		\label{eq:superrelevant-set}
		R_q^\star(\tau;k)
		=
		\operatorname{top}_{n_{\text{keep}}} \big\{\hat{s}_i\big\}_{i \in R_q(\tau;k)},
	\end{equation}
	where $n_{\text{keep}}=\max(\lceil k\cdot\text{min\_frac}\rceil,\,p+1)$. If the L1 penalty shrinks all coefficients to zero (no discriminative signal in the neighborhood), the fallback ranks observations directly by $\phi_{q,\tau}(i)$ and retains the top $n_{\text{keep}}$. Synthetic controls are generated from $\{(x_i,y_i):i\in R_q^\star(\tau;k)\}$ and the final estimate $\widehat\beta_q(\tau)$ is computed on the filtered set plus synthetic controls.
	
	Let $\mathcal{T}=\{\tau_1,\dots,\tau_T\}$ be evaluation centers (e.g., equally spaced times).
	For each query $q$, the procedure yields a coefficient trajectory
	\[
	S_q=\big\{\widehat{\beta}_q(\tau_t)\big\}_{t=1}^T,
	\]
	and potentially a scalar subseries $S_{q,j}=\{\widehat{\beta}_{q,j}(\tau_t)\}_{t=1}^T$ for a covariate index $j$ of interest.
	
	\section{Ordinal pattern analysis of dynamics}
	
	We apply ordinal-symbolic analysis either to (A) the coefficient trajectory $S_{q,j}$ (\emph{dynamic effects}) or to (B) a relevance-dynamics statistic such as $|R_q(\tau;k)|$, mean neighbor distance, or an entropy of the relevance weights (\emph{dynamic relevance}).

	\begin{definition}[Embedding and ordinal pattern]
		Fix an embedding dimension $D\ge 2$ and a delay $\delta\ge 1$.
		Given a scalar time series $\{z_t\}_{t=1}^T$, for each $t$ such that $t+(D-1)\delta\le T$, define the embedded vector
		\[
		\mathbf{z}_t=(z_t, z_{t+\delta}, \dots, z_{t+(D-1)\delta}).
		\]
		The \emph{ordinal pattern} $\pi_t$ is the permutation of $\{1,\dots,D\}$ that ranks the components of $\mathbf{z}_t$ from smallest to largest (ties handled by a fixed rule, e.g.\ order of appearance).
	\end{definition}

	Let $\mathcal{S}_D$ be the set of all $D!$ ordinal patterns and let $p(\pi)$ be the empirical frequency of pattern $\pi$ across the embedded vectors.
	The permutation entropy is the Shannon entropy of this empirical distribution,
	\[
	H_{\text{PE}}(z)
	=
	-\sum_{\pi\in\mathcal{S}_D} p(\pi)\log p(\pi).
	\]
	Low entropy indicates a small number of dominant ordinal shapes (high predictability), while high entropy indicates many patterns (complex or noisy dynamics); for Bandt--Pompe patterns $H_{\text{PE}}\in[0,\log D!]$, with the upper bound attained under a uniform distribution over all $D!$ patterns. The other ordinal-complexity measures used later in the paper (weighted, multiscale, conditional, dispersion, and transition-network entropy) are likewise unnormalized Shannon entropies of their respective empirical distributions, each with its own natural upper bound rather than a common $[0,1]$ scale.

	We seek a time window that strikes a balance between locality (adaptability) and stability.
	We formalize this as an individualized tuning rule over candidate half-widths $h\in\mathcal{H}$.

	\begin{definition}[Stability score (example)]\label{def:stability}
		For a fixed query $q$ and a candidate window half-width $h$, define a stability score
		\[
		\mathrm{Stab}_q(h)
		=
		-\Var_{t\in\{1,\dots,T\}}\!\Big(\widehat{\beta}_{q,j}(\tau_t;h)\Big),
		\]
		subject to the feasibility constraint $|R_q(\tau_t;k;h)|\ge n_{\min}$ for all $t$.
		Alternative stability scores include robust dispersion (MAD), smoothness penalties $\sum_t |\Delta \widehat{\beta}|$, or a Jaccard stability of reference sets across time.
	\end{definition}

	This negative-variance criterion deliberately trades bias for variance, rewarding smooth, low-variance trajectories over tight tracking of abrupt change; Section~\ref{subsec:limitations} discusses this trade-off and its consequences for break detection.

	Then select
	\[
	\widehat{h}_q=\argmax_{h\in\mathcal{H}} \mathrm{Stab}_q(h).
	\]
	This produces an individualized time-locality parameter and can be reported jointly with ordinal summaries (e.g., the dominant pattern under $\widehat{h}_q$).
	
	To broaden the descriptive toolkit, we incorporate seven methodologies that can be applied to $S_{q,j}$. This procedures can be integrated into a single one, Algorithm~\ref{alg:diopa}.
	\begin{enumerate}
		\item \textbf{Bandt--Pompe (classical permutation entropy).} Ordinal patterns from rank order in windows of length $D$. 
		\item \textbf{Weighted permutation entropy.} Weight each pattern occurrence by an amplitude proxy (e.g., local variance) to reflect magnitude as well as order. 
		\item \textbf{Slope-based symbolic dynamics.} Encode the signs (and possibly thresholds) of successive differences. 
		\item \textbf{Multiscale ordinal analysis.} Apply coarse-graining at multiple scales before ordinal analysis to capture dynamics at different frequencies.
		\item \textbf{Conditional ordinal entropy.} Compute entropy of $\pi_t$ conditional on $\pi_{t-1}$ to capture memory/predictability in transitions. 
		\item \textbf{Dispersion entropy (hybrid discretization + ordinal).} Discretize values into classes and analyze patterns of discretized symbols for improved noise robustness. 
		\item \textbf{Transition network of ordinal patterns.} Build a directed graph on patterns with edge weights as transition frequencies, revealing dominant cycles or absorbing behavior. 
	\end{enumerate}
	
    The Dynamic Individualized Ordinal Pattern Analysis (DIOPA) procedure integrates two critical phases: first, an adaptive estimation phase, where the trajectory of the coefficient $\beta_q(\tau)$ is reconstructed through relevance filtering. Second,  a symbolic analysis phase, where the resulting series is mapped into a space of ordinal patterns to quantify their predictability and stability. This procedure not only estimates a trajectory of coefficients, but also extracts the latent informational structure of said evolution. The workflow is divided into three modular stages: (i) the construction of the dynamic neighborhood, which uses covariate and temporal distances; (ii) robust estimation, which may include super-relevant Shapley-Lasso filtering and augmentation of synthetic data; and (iii) ordinal mapping, where the series of coefficients is discretized into permutations to calculate their entropy and stability.
    
	\begin{algorithm}[hbt!]
		\caption{Dynamic Individualized Ordinal Pattern Analysis (DIOPA)}
		\label{alg:diopa}
		\begin{algorithmic}[1]
			\Require Dataset $\mathcal{D}=\{(x_i,y_i,t_i)\}_{i=1}^n$; query $q=(x_0,t_0)$; evaluation times $\mathcal{T}=\{\tau_1,\dots,\tau_T\}$
			\Require Mode $\in\{1,2,3\}$; candidate windows $\mathcal{H}$ (Mode 1/3); neighbor count $k$; minimum size $n_{\min}$
			\Require Synthetic count $n_{\mathrm{syn}}$; weights $\omega_{\mathrm{real}},\omega_{\mathrm{syn}}$; synthetic generator choice
			\Require (Mode 3) Shapley budget $B$, tolerance $\gamma$, Lasso penalty $\lambda$
			\Require Ordinal parameters $(D,\delta)$; choice of scalar series (effects or relevance)
			\Ensure Coefficient series $S_q$; ordinal distribution $p(\pi)$; entropy summary $H$; selected window $\widehat{h}_q$
			
			\For{each candidate $h\in\mathcal{H}$ (if applicable)}
			\For{each $\tau\in\mathcal{T}$}
			\State Build pool $\mathcal{I}_\tau$ (rolling/cumulative) and compute relevance scores $s_{q,\tau}(i)$
			\State Select candidate set $R_q(\tau;k)$ using top-$k$ scores
			\State Set $\widetilde R_q(\tau;k)\gets R_q(\tau;k)$
			\If{Mode $=3$}
			\State Fit preliminary predictor $\widehat f_{\tau}$ on $\widetilde R_q(\tau;k)$
			\State Approximate data Shapley values $\phi_{q,\tau}(i)$ for $i\in \widetilde R_q(\tau;k)$ using budget $B$
			\State Compute loss indicators $L_{q,\tau}(i)=\IndFn\{|y_i-\widehat f_{\tau}(x_i)|\le \gamma\}$
			\State Normalize $\phi'_{q,\tau}(i)$ (skip/regularize if denominator is $0$)
			\State Fit L1-penalized logistic model (Eq.~\ref{eq:lasso-screen}) on $\{(L_{q,\tau}(i),\mathbf{z}_i)\}_{i\in\widetilde R_q}$; score each $i$ by $\hat s_i=\hat\alpha_0+\hat{\boldsymbol{\alpha}}^\top\mathbf{z}_i$ and set $R_q^\star(\tau;k)=\operatorname{top}_{n_{\text{keep}}}\{\hat s_i\}$
			\State Update $\widetilde R_q(\tau;k)\gets R_q^\star(\tau;k)$
			\EndIf
			\If{synthetic augmentation enabled}
			\State Generate $\{(x^{(s)}_\ell,y^{(s)}_\ell)\}_{\ell=1}^{n_{\mathrm{syn}}}$ from neighborhood $\widetilde R_q(\tau;k)$
			\EndIf
			\State Estimate $\widehat{\beta}_q(\tau;h)$ by weighted least squares (real + synthetic) on $\widetilde R_q(\tau;k)$
			\EndFor
			\State Form series $S_{q,j}(h)=\{\widehat{\beta}_{q,j}(\tau_t;h)\}_{t=1}^T$ (or a relevance-derived scalar)
			\State Compute ordinal patterns $\{\pi_t\}$ from $(D,\delta)$ and frequencies $p_h(\pi)$
			\State Compute entropy summary $H_h$ (e.g., permutation entropy)
			\State Compute stability score $\mathrm{Stab}_q(h)$ (e.g., negative variance)
			\EndFor
			\State Select $\widehat{h}_q=\argmax_{h\in\mathcal{H}} \mathrm{Stab}_q(h)$ (or skip for Mode 2 if not tuning)
			\State Output $S_q(\widehat{h}_q)$, $p_{\widehat{h}_q}(\pi)$, $H_{\widehat{h}_q}$
		\end{algorithmic}
	\end{algorithm}

	\section{Methodological modes}
We consider now different modes in which the procedure can be carried out. The first one involves using a rolling window with synthetic controls. Here, each evaluation time $\tau$ uses a symmetric fixed-width time window, selects $k$ nearest neighbors in covariate space within that window, optionally generates synthetic controls from the neighborhood, and estimates $\widehat{\beta}_q(\tau)$ via weighted least squares.
This mode is designed to be highly adaptive to local structural changes but may exhibit higher estimation noise due to a smaller effective sample size.

Another mode involves a cumulative pool with synthetic controls. The pool at time $\tau$ contains all observations up to $\tau$, after which the same relevance-based neighbor selection and optional synthetic augmentation are applied. This produces smoother coefficient paths and lower ordinal entropy in many settings, but can suffer from anchoring when older data become less relevant after a regime shift.

Finally, we consider a rolling window with Shapley-Lasso filtering (Mode 3). 	This mode aims to maintain the time adaptivity of the rolling window while removing neighbors that are close in covariates but contribute weakly (or inconsistently) to the query-specific prediction.

Operationally, it applies a double filter: (i) spatial/temporal relevance (top-$k$ under $s_{q,\tau}$) and (ii) predictive contribution (Shapley valuation + Lasso screening), yielding $R_q^\star(\tau;k)$; synthetic controls are generated only from this filtered set, and the WLS estimate is computed on the filtered real+synthetic data (Section~\ref{subsec:superrelevant}).

Accordingly, the ordinal entropy of Mode 3 is expected to lie between the high-entropy rolling mode (high adaptivity but noisier estimation) and the low-entropy cumulative mode (smooth but potentially anchored), while improving robustness to non-representative neighbors.

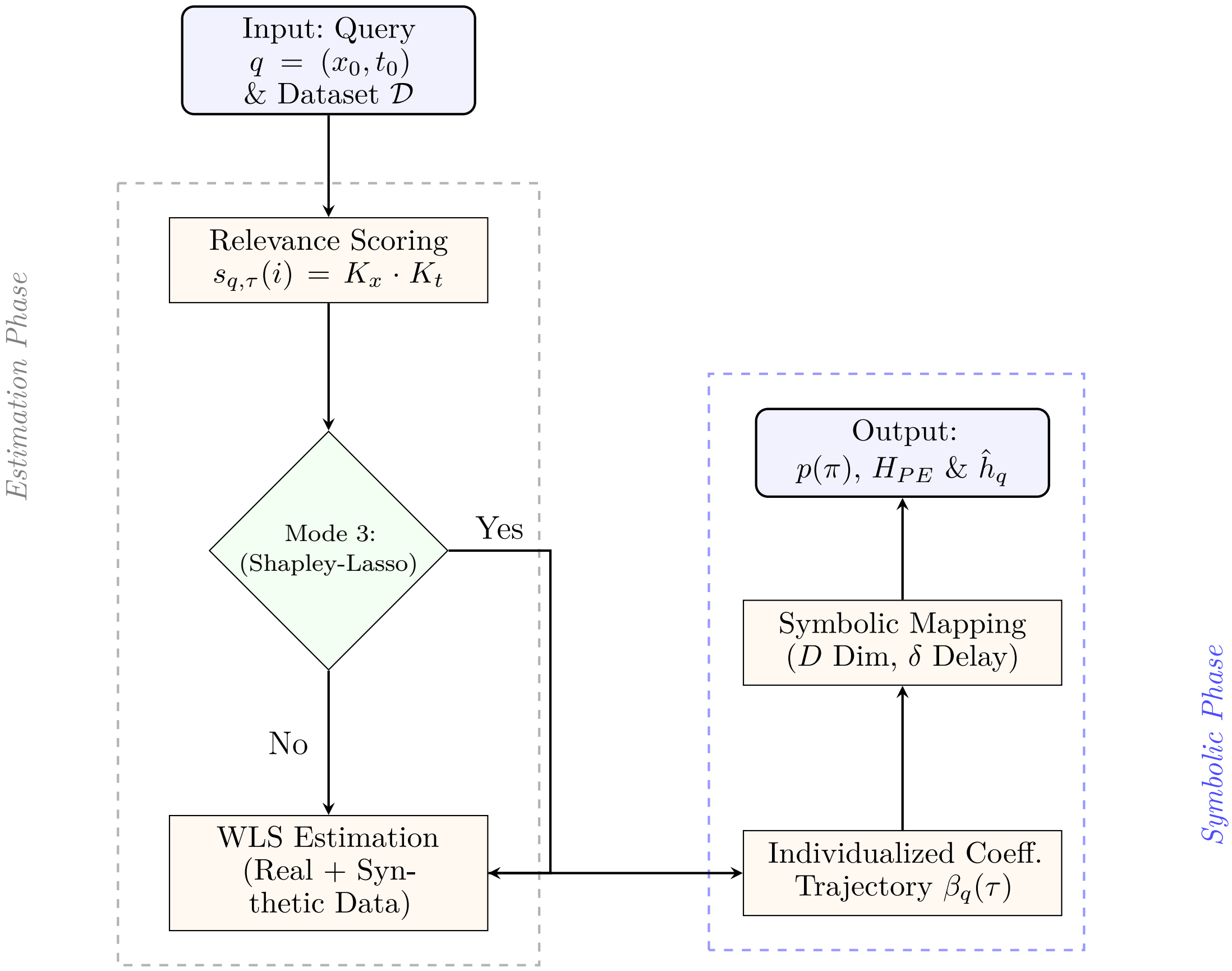
\begin{figure}[htbp]
    \centering
    \begin{tikzpicture}[
        node distance=1.2cm and 1.5cm,
        startstop/.style={rectangle, rounded corners, draw=black, thick, fill=blue!5, text width=3.2cm, align=center, minimum height=1cm, font=\small},
        process/.style={rectangle, draw=black, fill=orange!5, text width=3.5cm, align=center, minimum height=1cm, font=\small},
        decision/.style={diamond, draw=black, fill=green!5, text width=2.2cm, align=center, inner sep=0pt, font=\footnotesize},
        arrow/.style={thick,->,>=stealth}
    ]

    \node (start) [startstop] {Input: Query $q = (x_0, t_0)$ \\ \& Dataset $\mathcal{D}$};
    
    \node (relevance) [process, below=of start] {Relevance Scoring \\ $s_{q,\tau}(i) = K_x \cdot K_t$};
    
    \node (filter) [decision, below=of relevance, yshift=-0.3cm] {Mode 3: \\ (Shapley-Lasso)};
    
    \node (est) [process, below=of filter, yshift=-0.5cm] {WLS Estimation \\ (Real + Synthetic Data)};
    
    \node (traj) [process, right=of est, xshift=1.5cm] {Individualized Coeff. \\ Trajectory $\beta_q(\tau)$};
    
    \node (ordinal) [process, above=of traj, yshift=0.5cm] {Symbolic Mapping \\ ($D$ Dim, $\delta$ Delay)};
    
    \node (out) [startstop, above=of ordinal] {Output: \\ $p(\pi)$, $H_{PE}$ \& $\hat{h}_q$};

    \draw [arrow] (start) -- (relevance);
    \draw [arrow] (relevance) -- (filter);
    \draw [arrow] (filter) -- node[anchor=east, xshift=-0.1cm] {No} (est);
    \draw [arrow] (filter.east) -- node[anchor=south] {Yes} ++(1.2,0) |- (est.east);
    \draw [arrow] (est) -- (traj);
    \draw [arrow] (traj) -- (ordinal);
    \draw [arrow] (ordinal) -- (out);

\begin{scope}[on background layer]
        \draw[dashed, gray!60, thick] ($(relevance.north west)+(-0.6,0.4)$) rectangle ($(est.south east)+(0.6,-0.4)$);
        \node[gray, font=\itshape\small, rotate=90] at ($(relevance.west)+(-1.8,-1.5)$) {Estimation Phase};

        \draw[dashed, blue!40, thick] ($(traj.south west)+(-0.4,-0.4)$) rectangle ($(out.north east)+(0.4,0.4)$);
        \node[blue!70, font=\itshape\small, rotate=90] at ($(traj.east)+(1.8,1.5)$) {Symbolic Phase};
    \end{scope}

    \end{tikzpicture}
    \caption{Flowchart of the DIOPA Algorithm. The process integrates relevance-based individualized estimation with ordinal pattern analysis to characterize the dynamic behavior of the coefficients.}
    \label{fig:diopa_flowchart}
\end{figure}

To finish the presentation of the algorithm and the procedure, we can see the diagram presented in Figure \ref{fig:diopa_flowchart}, where the ordinal mapping process transforms the continuous series of coefficients into a sequence of discrete symbols. This transformation is crucial because it allows measures such as Dispersion Entropy or Transition Networks to identify structural regularities that simple variance would omit - especially in high volatility environments (such as the electricity market, which is used as an illustration below). First, the Estimation Phase handles the adaptive construction of the reference set for a given query $q$. By calculating relevance scores that account for both covariate similarity and temporal proximity, the algorithm generates a sequence of individualized coefficients $\beta_q(\tau)$. This phase includes an optional filtering step (Mode 3) based on Shapley values or Lasso to ensure that only the most informative neighbors contribute to the local model, as well as synthetic data augmentation to stabilize estimates in data-sparse windows.Second, the Symbolic Phase transforms the continuous trajectory of these coefficients into a discrete symbolic space. Through ordinal mapping—parameterized by embedding dimension $D$ and delay $\delta$—we extract the underlying distribution of permutations $p(\pi)$. This allows us to quantify the structural complexity of the effect's evolution via Permutation Entropy ($H_{PE}$) and ultimately select the optimal individualized window size $\hat{h}_q$ that maximizes the stability of the inferred relationship.

	\begin{table}[t]
		\centering
		\caption{Summary of the three methodological modes (qualitative).}
		\label{tab:modes}
		\begin{tabular}{@{}p{2.5cm}p{3.2cm}p{3.2cm}p{3.2cm}@{}}
			\toprule
			Dimension & \makecell{Mode 1 \\ (Rolling)} & \makecell{Mode 2 \\ (Cumulative)} & \makecell{Mode 3 \\ (Rolling + Shapley)} \\
			\midrule
			Pool & Fixed window around $\tau$ & All data up to $\tau$ & Fixed window around $\tau$ \\
			Selection & kNN by relevance score & kNN by relevance score & kNN + Shapley/Lasso filtering \\
			Dynamic relevance & High & Low & Very high \\
			Stability & Medium & High & Medium--Low \\
			Robustness to outliers & Medium & Low & High \\
			Computational cost & Moderate & Moderate--High & High \\
			\bottomrule
		\end{tabular}
	\end{table}
	
	\section{Illustrations}

\subsection{Synthetic Data}
\label{subsec:synthetic-data}

       We start with a simple example. Consider $n=500$ observations with $p=3$ covariates $X_{ij}\overset{\text{iid}}{\sim}\mathcal{N}(0,1)$ and a coefficient change at $t=300$ affecting only the second coordinate:
	\[
	\beta(t)=
	\begin{cases}
		(1.0,\;0.5,\;0.3), & t\le 300,\\
		(1.0,\;1.5,\;0.3), & t>300,
	\end{cases}
	\qquad
	y_i=x_i^\top\beta(t_i)+\varepsilon_i,\;\;\varepsilon_i\sim\mathcal{N}(0,0.25).
	\]

	\begin{table}[t]
		\centering
		\caption{Synthetic experiment parameters.}
		\label{tab:simparams}
		\begin{tabular}{@{}lll@{}}
			\toprule
			Parameter & Value & Description \\
			\midrule
			$n$ & 500 & Number of observations \\ 
			$p$ & 3 & Number of covariates \\ 
			$k$ & 30 & Nearest neighbors per time point \\ 
			$n_{\mathrm{syn}}$ & 50 & Synthetic controls per time point \\ 
			Window size & 41 & Total window length (example) \\
			Evaluation centers & $30,40,\dots,490$ & 48 evaluation points \\ 
			$\omega_{\mathrm{real}}$ & 1.0 & Weight assigned to real observations \\ 
			$\omega_{\mathrm{syn}}$ & 0.5 & Weight assigned to synthetic observations \\ 
			$D$ & 3 & Ordinal embedding dimension \\ 
			$\delta$ & 1 & Ordinal embedding delay \\
			Change time & 300 & Structural change location \\ 
			\bottomrule
		\end{tabular}
	\end{table}
	
\begin{figure}[hbt!]
		\centering
    \includegraphics[width=1\linewidth]{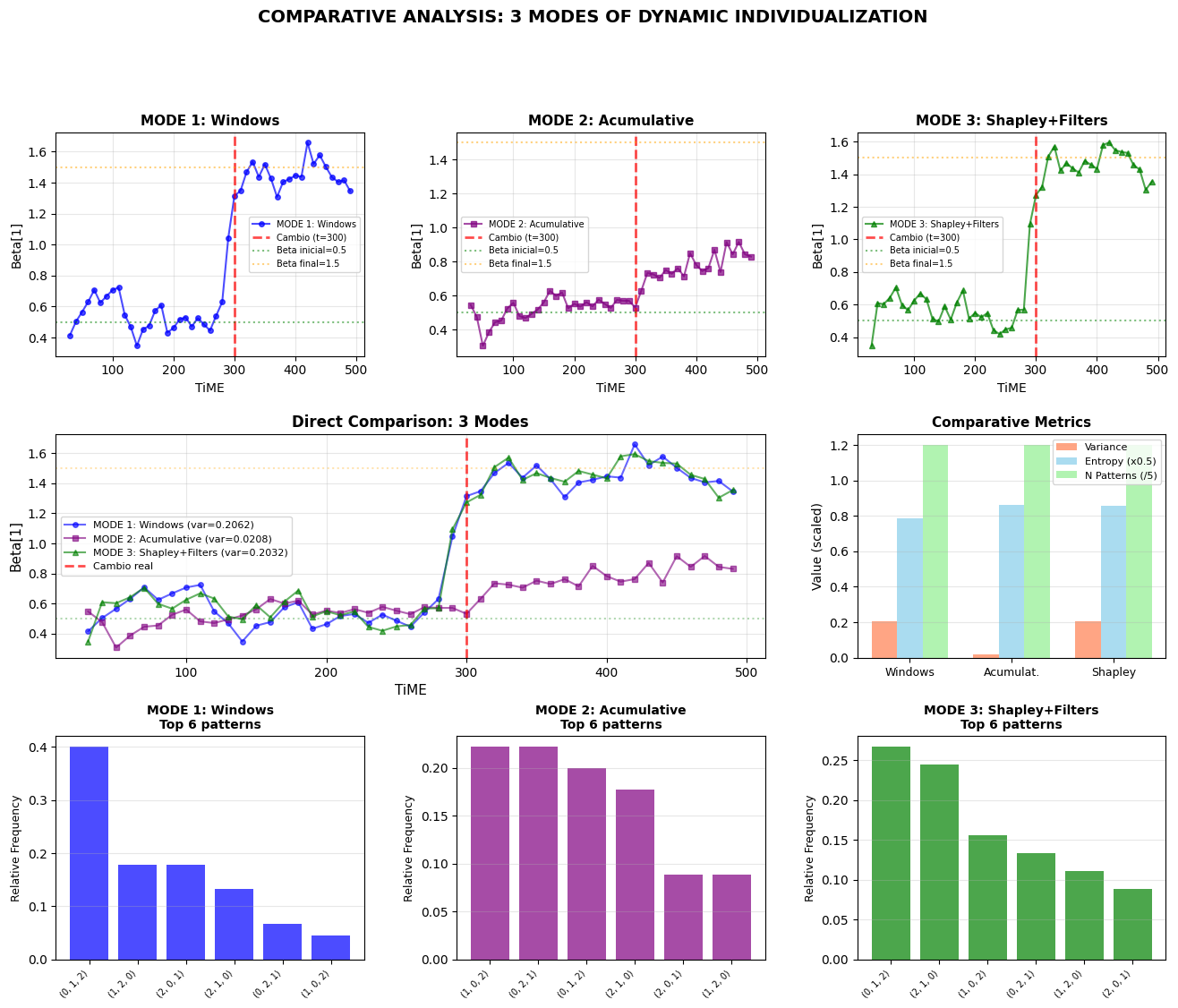}
    \caption{Distribution of individualized coefficients over time and accumulated ordinal patterns for the synthetic experiment}
    
		\label{fig:synthetic_betas_patterns}
	\end{figure}

\begin{figure}[hbt!]
		\centering
		\includegraphics[width=1\linewidth]{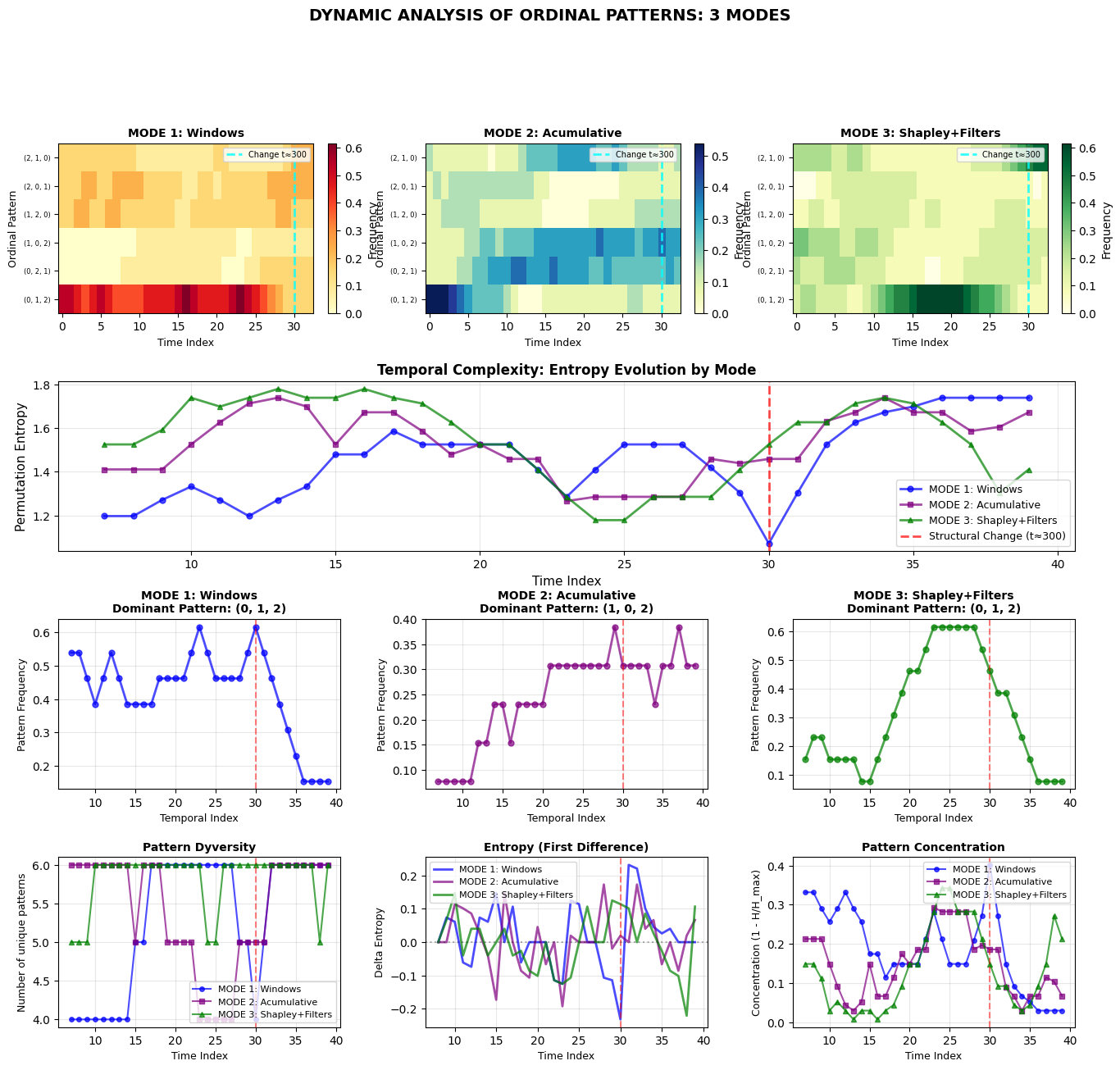}
    \caption{Empirical distribution of ordinal patterns for the synthetic experiment}
   
		\label{fig:synthetic_patterns}
	\end{figure}

	In this first setting, we use a Bandt-Pompe distribution, with $D=3$, $\tau=1$. Figure~\ref{fig:synthetic_betas_patterns} shows distributions of coefficient estimates and accumulated ordinal pattern counts, while Figure~\ref{fig:synthetic_patterns} depicts the distribution of ordinal patterns, to compare methodologies and highlight the break impact on the second coefficient component.

    Table \ref{tab:comparative_stats_beta} shows the descriptive statistics of the coefficient of interest (the one with the structural change). It can be seen that the results differ but the patterns found are the same (six patterns in total, shared between the three modes). What changes between the proposed modes are the distribution of this patterns, as shown in the figures.

\begin{table}[hbt!]
    \centering
    \caption{Comparative Statistics ($\beta[1]$)}
    \label{tab:comparative_stats_beta}
    \begin{tabular}{lccc}
        \toprule
        \textbf{Metric} & \makecell{\textbf{Mode 1:} \\ \textbf{Windows}} & \makecell{\textbf{Mode 2:} \\ \textbf{Accumulative}} & \makecell{\textbf{Mode 3:} \\ \textbf{Shapley+Filtering}} \\
        \midrule
        Mean                     & 0.9367 & 0.6283 & 0.9495 \\
        Std. Deviation           & 0.4540 & 0.1444 & 0.4507 \\
        Variance                 & 0.2062 & 0.0208 & 0.2032 \\
        Permutation Entropy      & 1.5682 & 1.7277 & 1.7142 \\
        95\% CI (entropy)\footnotemark & $[1.384,\ 1.753]$ & $[1.631,\ 1.825]$ & $[1.601,\ 1.827]$ \\
        Unique Patterns          & 6      & 6      & 6      \\
        \midrule
        \midrule
        \multicolumn{4}{l}{\textbf{Ground Truth Values:}} \\
        \multicolumn{4}{l}{Initial $\beta[1]$ ($t < 300$): $0.5000$\qquad Final $\beta[1]$ ($t \ge 300$): $1.5000$} \\
        \bottomrule
    \end{tabular}
\end{table}
\footnotetext{Analytic 95\% confidence interval via the Basharin (1959) delta-method asymptotic variance for the plug-in Shannon entropy of a multinomial, $\mathrm{SE}(\widehat H)\approx\sqrt{\big(\sum_\pi \widehat p_\pi(\log \widehat p_\pi)^2-\widehat H^2\big)/T}$, with $T$ the number of overlapping ordinal-pattern windows. This classical formula assumes i.i.d.\ multinomial sampling and does not correct for the serial dependence among overlapping windows; \citet{Rey2023} develop a refined asymptotic theory for permutation entropy that explicitly accounts for this dependence via a multivariate delta method, which we flag as a natural refinement for future work rather than replicate here.}

The synthetic experiment confirms that the methodology is highly sensitive to structural breaks. At $t=300$, where the coefficient $\beta$ experiences a discrete jump, we observe a differentiated behavior between modes: 
\begin{itemize}
    \item Transition Detection: Mode 1 (Windows Rolling) shows an immediate peak in Permutation Entropy ($H_{PE}$) during the break, signaling a transient loss of predictability as the window adapts to the new regime.
    \item Ordinal Metrics: Pattern analysis reveals that before the break, a stability pattern dominates (e.g. $(1,1,1)$ if there is white noise or smooth trends), while the break introduces "jump" patterns that the algorithm identifies to adjust the stability score $Stab_q(h)$.
    \item Robustness: the benefit of synthetic controls is regime-dependent rather than uniform; see the ablation study in Section~\ref{subsec:ablation} and the summary in Section~\ref{subsec:limitations}.
\end{itemize}

\subsection{Extended Synthetic Experiments and Quantitative Validation}
\label{subsec:results-extended}

The illustration above uses a single abrupt break in a low-dimensional setting ($n=500$, $p=3$). To address the request for standardized, quantitative validation metrics and for evaluation beyond this narrow design, we extend the synthetic study along three axes: (i) the \emph{shape} of the regime change (abrupt vs.\ smooth), (ii) the \emph{number} of breaks (one vs.\ two), and (iii) \emph{dimensionality} ($p=3$ vs.\ $p=20$). Table~\ref{tab:scenarios} summarizes the four resulting scenarios; all other settings (kernel choice, $k=30$, evaluation grid) match Table~\ref{tab:simparams} unless noted.

\begin{table}[htbp]
\centering
\caption{Extended synthetic scenarios.}
\label{tab:scenarios}
\begin{tabular}{@{}llll@{}}
\toprule
Scenario & $n$ & $p$ & Design \\
\midrule
\texttt{single\_break} & 500 & 3 & one abrupt break at $t=300$ (Section~\ref{subsec:synthetic-data} baseline) \\
\texttt{multi\_break} & 800 & 3 & two abrupt breaks at $t=267,533$ \\
\texttt{smooth\_transition} & 500 & 3 & one smooth (logistic) transition centered at $t=300$ \\
\texttt{highdim} & 1000 & 20 & one abrupt break at $t=500$, $p=20$ covariates \\
\bottomrule
\end{tabular}
\end{table}

\subsubsection{Validation metrics: RMSE, bias, and F1}

Responding directly to the concern that our evaluation metrics were limited to permutation entropy, pattern counts, and variance, we report three standardized metrics for every scenario $\times$ mode combination: the root mean squared error (RMSE) and bias of $\widehat\beta_{q,j}(\tau)$ against the known ground-truth $\beta_j(\tau)$, and the F1 score for break detection, comparing breakpoints recovered by applying the PELT algorithm \citep{Killick2012} to DIOPA's own estimated trajectory $\widehat\beta_q(\tau)$ against the true break locations (tolerance window of $\pm 20$ time steps). To address the absence of uncertainty quantification, each cell of Table~\ref{tab:extended-metrics} is now a mean over 8 independent replications (data-generating seeds 1--8) together with a 95\% percentile bootstrap confidence interval, alongside a plain rolling-OLS baseline (no relevance weighting, no synthetic controls) for reference.

\begin{table}[htbp]
\centering
\small
\caption{RMSE, bias, and break-detection F1 across scenarios and estimation modes. Each cell reports the mean over 8 replications (seeds 1--8) with the 95\% percentile bootstrap CI in brackets.}
\label{tab:extended-metrics}
\resizebox{\textwidth}{!}{%
\begin{tabular}{@{}llrrr@{}}
\toprule
Scenario & Mode & RMSE & Bias & F1 \\
\midrule
\multirow{4}{*}{\texttt{single\_break}}
 & Plain OLS (baseline) & 0.152 [0.135, 0.166] & $-0.014$ [$-0.062$, $+0.029$] & 1.00 [1.00, 1.00] \\
 & Mode 1: Window & 0.159 [0.147, 0.171] & $-0.012$ [$-0.059$, $+0.031$] & 1.00 [1.00, 1.00] \\
 & Mode 2: Cumulative & 0.636 [0.463, 0.870] & $-0.418$ [$-0.574$, $-0.295$] & 0.42 [0.00, 1.00] \\
 & Mode 3: Shapley-Lasso & 0.222 [0.173, 0.279] & $-0.052$ [$-0.118$, $-0.016$] & 1.00 [1.00, 1.00] \\
\midrule
\multirow{4}{*}{\texttt{multi\_break}}
 & Plain OLS (baseline) & 0.165 [0.152, 0.176] & $-0.004$ [$-0.051$, $+0.033$] & 1.00 [1.00, 1.00] \\
 & Mode 1: Window & 0.171 [0.161, 0.186] & $-0.004$ [$-0.052$, $+0.030$] & 1.00 [1.00, 1.00] \\
 & Mode 2: Cumulative & 0.646 [0.504, 0.830] & $+0.054$ [$-0.240$, $+0.469$] & 0.15 [0.00, 0.64] \\
 & Mode 3: Shapley-Lasso & 0.213 [0.181, 0.268] & $-0.034$ [$-0.079$, $+0.016$] & 1.00 [1.00, 1.00] \\
\midrule
\multirow{4}{*}{\texttt{smooth\_transition}}
 & Plain OLS (baseline) & 0.122 [0.114, 0.138] & $-0.015$ [$-0.072$, $+0.029$] & 1.00 [1.00, 1.00] \\
 & Mode 1: Window & 0.131 [0.120, 0.147] & $-0.014$ [$-0.065$, $+0.031$] & 1.00 [1.00, 1.00] \\
 & Mode 2: Cumulative & 0.561 [0.407, 0.788] & $-0.407$ [$-0.569$, $-0.279$] & 0.54 [0.00, 1.00] \\
 & Mode 3: Shapley-Lasso & 0.190 [0.139, 0.237] & $-0.055$ [$-0.140$, $-0.014$] & 1.00 [1.00, 1.00] \\
\midrule
\multirow{4}{*}{\texttt{highdim} ($p=20$)}
 & Plain OLS (baseline) & 0.188 [0.167, 0.214] & $+0.003$ [$-0.049$, $+0.047$] & 1.00 [1.00, 1.00] \\
 & Mode 1: Window & 0.191 [0.166, 0.214] & $+0.005$ [$-0.044$, $+0.048$] & 1.00 [1.00, 1.00] \\
 & Mode 2: Cumulative & 0.557 [0.382, 0.744] & $-0.326$ [$-0.452$, $-0.134$] & 0.00 [0.00, 0.00] \\
 & Mode 3: Shapley-Lasso & 0.607 [0.446, 0.806] & $-0.082$ [$-0.175$, $+0.037$] & 0.75 [0.00, 1.00] \\
\bottomrule
\end{tabular}%
}
\end{table}

Three patterns emerge consistently, and the confidence intervals reveal how much confidence each warrants. First, Mode 2 (cumulative pool) attains the worst RMSE by a wide margin in every scenario and its F1 confidence interval is degenerate at $0$ in three of the four scenarios (and includes $0$ as its lower bound in the fourth): its anchoring to historical data (Section~\ref{subsec:results-extended} and Discussion below) is severe enough that PELT detects no genuine break in its trajectory, confirming quantitatively the smoothing-bias concern raised about the negative-variance stability score. Second, Modes 1 and 3 recover every true break exactly (F1$=1.00$, with a degenerate CI) in the three low- and moderate-dimensional designs; in the high-dimensional scenario, however, Mode 1 still attains F1$=1.00$ but Mode 3's F1 falls to a mean of $0.75$ with a wide CI of $[0,1]$, indicating that Shapley-Lasso break detection is no longer reliable once the identifiability floor binds (Section~\ref{subsec:limitations}). Third, and more critically, Mode 3 is \emph{not} uniformly preferable to Mode 1: in the low-dimensional scenarios its Shapley-Lasso filtering trades a modest RMSE increase for added robustness, but in the high-dimensional scenario ($p=20$) its mean RMSE (0.607) is more than three times that of Mode 1 (0.191), and the two confidence intervals do not overlap; Section~\ref{subsec:limitations} discusses the mechanism behind this degradation.

\begin{figure}[htbp]
\centering
\includegraphics[width=0.85\linewidth]{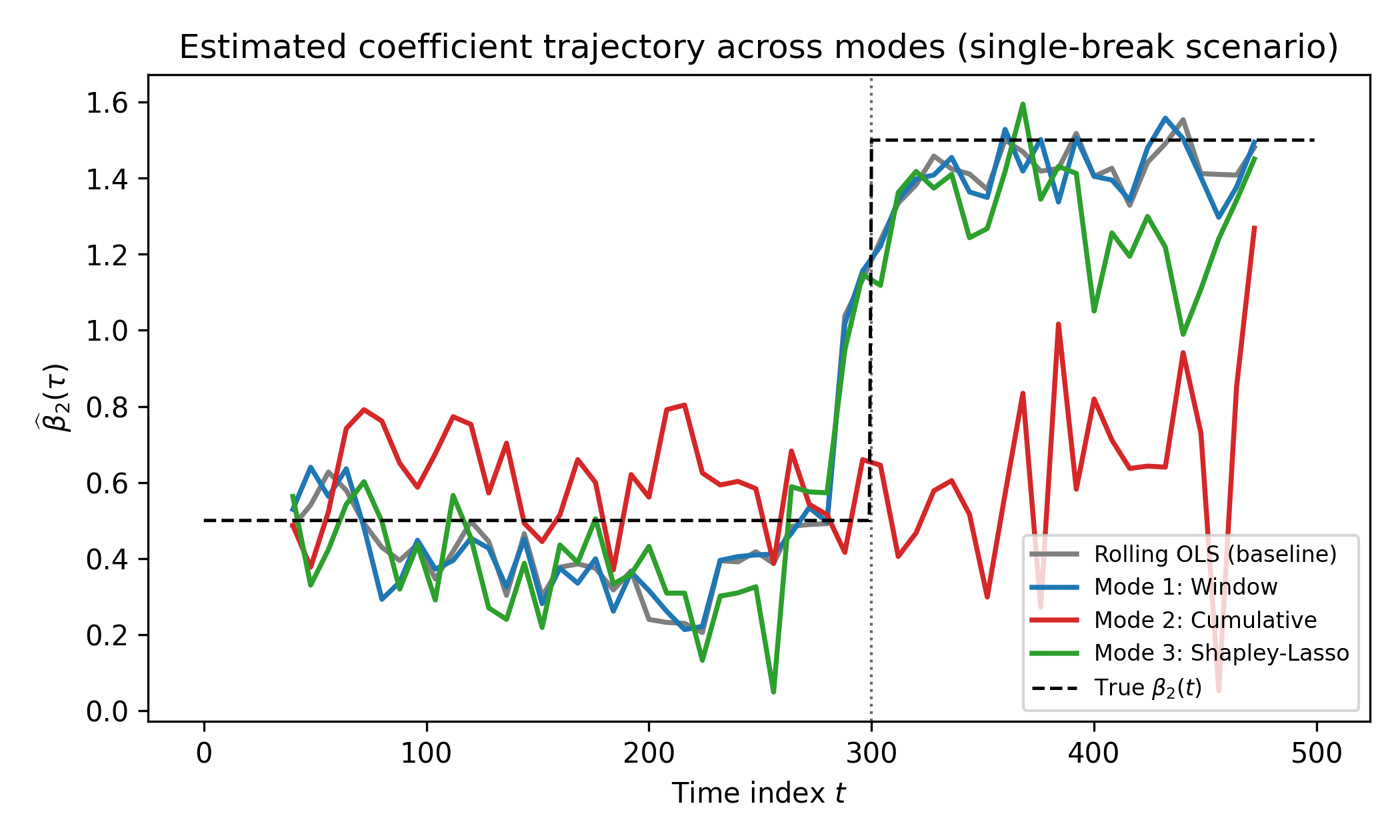}
\caption{Estimated coefficient trajectories $\widehat\beta_2(\tau)$ by mode against the ground truth, \texttt{single\_break} scenario. The cumulative pool (Mode 2) lags visibly after the break at $t=300$.}
\label{fig:trajectories-singlebreak}
\end{figure}

Figure~\ref{fig:trajectories-singlebreak} illustrates the qualitative counterpart of these numbers for \texttt{single\_break}: Mode 2's trajectory visibly lags the true coefficient path well past the break, while Modes 1 and 3 track it closely.

\subsubsection{Ablation: synthetic-control generation mechanisms}
\label{subsec:ablation}

We directly address the request for an ablation of the three synthetic-control mechanisms (Gaussian neighborhood, parametric bootstrap, SMOTE-style interpolation) against a no-synthetic-controls baseline, with statistical significance assessed via bootstrap confidence intervals (8 seeds per cell, percentile CIs on the percentage MSE reduction relative to no synthetic controls). We test two regimes per scenario where available: a \emph{well-provisioned} regime ($k=30$, matching Table~\ref{tab:simparams}) and a \emph{thin-neighborhood} regime in which $k$ is set close to the identifiability floor $p+1$.

\begin{table}[htbp]
\centering
\caption{Percentage MSE reduction from synthetic controls (bootstrap generator) vs.\ no synthetic controls, by regime. Gaussian and SMOTE generators are omitted as they showed no significant effect in any regime (full results in \texttt{ablation\_synthetic\_controls.csv}).}
\label{tab:ablation}
\small
\begin{tabular}{@{}lp{3.5cm}rr@{}}
\toprule
Scenario & Regime & \makecell[r]{\% MSE reduction \\ (bootstrap)} & 95\% CI \\
\midrule
\texttt{single\_break} & well-provisioned ($k=30$, $p=3$) & $-1.2\%$ & $[-20.1,\ 11.6]$ \\
\texttt{single\_break} & thin ($k=6$, $p=3$) & $-0.7\%$ & $[-12.4,\ 7.2]$ \\
\texttt{multi\_break} & well-provisioned ($k=30$, $p=3$) & $-2.9\%$ & $[-10.3,\ 5.5]$ \\
\texttt{smooth\_transition} & well-provisioned ($k=30$, $p=3$) & $-11.2\%$ & $[-32.8,\ 7.7]$ \\
\texttt{highdim} & well-provisioned ($k=30$, $p=20$) & $+2.9\%$ & $[-5.3,\ 9.7]$ \\
\texttt{highdim} & thin ($k=22$, $p=20$) & $\mathbf{+66.4\%}$ & $\mathbf{[50.3,\ 78.4]}$ \\
\bottomrule
\end{tabular}
\end{table}

The picture is sharply regime-dependent. In every well-provisioned regime, the confidence interval for every generator includes zero: synthetic controls neither help nor hurt when $k$ is comfortably above $p+1$. The exception is the thin high-dimensional regime ($k=22$, only one more than the identifiability floor $p+1=21$): there, parametric-bootstrap synthetic controls reduce MSE by $66.4\%$ (CI excludes zero by a wide margin), while Gaussian and SMOTE controls show no significant benefit even there. This is consistent with the mechanism: bootstrap resampling preserves the empirical joint distribution of the thin neighborhood exactly, whereas the Gaussian model imposes a possibly misspecified parametric shape and SMOTE interpolation can dilute genuine local structure. Section~\ref{subsec:limitations} summarizes the resulting guidance on when synthetic controls are worth using.

\subsubsection{Shapley sampling budget and Lasso screening sensitivity}
\label{subsec:sensitivity}

To address the unspecified Monte Carlo sampling budget $B$ and the undiscussed selection criterion for the loss-indicator tolerance $\gamma$ (Equations~\ref{eq:data-shapley}--\ref{eq:loss-indicator}), we sweep $B$, the quantile level $\gamma_q$, and the Lasso regularization $C=1/\lambda$ on the \texttt{highdim} scenario ($p=20$), one factor at a time around the defaults $B=100$, $\gamma_q=0.5$, $C=1.0$. As with Table~\ref{tab:extended-metrics}, each row is now a mean over 8 replications (varying both the data-generating seed and the Shapley/synthetic-control sampling seed jointly) with a 95\% percentile bootstrap CI, rather than a single realization.

\begin{table}[htbp]
\centering
\small
\caption{Sensitivity of Mode 3 (Shapley-Lasso) RMSE to $B$, $\gamma_q$, and Lasso $C$, \texttt{highdim} scenario. Each row reports the mean over 8 replications with the 95\% percentile bootstrap CI in brackets.}
\label{tab:sensitivity}
\resizebox{\textwidth}{!}{%
\begin{tabular}{@{}lrrrr@{}}
\toprule
Sweep & Value & RMSE & Bias & Mean $|R_q^\star|$ \\
\midrule
\multirow{5}{*}{Shapley budget $B$}
 & 10  & 0.605 [0.399, 1.015] & $-0.075$ [$-0.178$, $+0.062$] & 21 [21, 21] \\
 & 25  & 0.605 [0.399, 1.012] & $-0.074$ [$-0.175$, $+0.062$] & 21 [21, 21] \\
 & 50  & 0.609 [0.397, 1.012] & $-0.071$ [$-0.175$, $+0.060$] & 21 [21, 21] \\
 & 100 & 0.603 [0.397, 1.013] & $-0.071$ [$-0.163$, $+0.061$] & 21 [21, 21] \\
 & 200 & 0.603 [0.397, 1.013] & $-0.072$ [$-0.163$, $+0.060$] & 21 [21, 21] \\
\midrule
\multirow{4}{*}{Loss-tolerance quantile $\gamma_q$}
 & 0.3 & 1.036 [0.602, 1.611] & $-0.151$ [$-0.373$, $+0.147$] & 21 [21, 21] \\
 & 0.5 & 0.603 [0.397, 1.013] & $-0.071$ [$-0.163$, $+0.061$] & 21 [21, 21] \\
 & 0.7 & 0.716 [0.470, 0.924] & $-0.163$ [$-0.313$, $-0.064$] & 21 [21, 21] \\
 & 0.9 & 0.745 [0.442, 1.494] & $-0.153$ [$-0.322$, $+0.101$] & 21 [21, 21] \\
\midrule
\multirow{3}{*}{Lasso $C$}
 & 0.1  & 0.799 [0.526, 1.098] & $-0.112$ [$-0.281$, $+0.154$] & 21 [21, 21] \\
 & 1.0  & 0.603 [0.397, 1.013] & $-0.071$ [$-0.163$, $+0.061$] & 21 [21, 21] \\
 & 10.0 & 0.637 [0.405, 1.236] & $-0.087$ [$-0.231$, $+0.011$] & 21 [21, 21] \\
\bottomrule
\end{tabular}%
}
\end{table}

Two findings stand out, and the multi-seed CIs sharpen (and in one case overturn) what a single realization suggested. First, the Monte Carlo estimate of $\phi_{q,\tau}$ is stable in $B$: the mean RMSE is essentially flat from $B=50$ onward and the four confidence intervals for $B\in\{25,50,100,200\}$ are almost identical, so $B=100$ remains an adequate default and larger budgets are not required for this $k$. Second, and more importantly, the last column shows $|R_q^\star(\tau;k)|=21=p+1$ \emph{identically across every configuration of $B$, $\gamma_q$, and $C$ tested, and across all 8 replications} (the CI collapses to a point, $[21,21]$): the adaptive-neighbor floor introduced in Section~\ref{sec:setup} is binding in this scenario regardless of how the Shapley/Lasso hyperparameters are tuned or how the data and sampling are reshuffled, so the local regression always operates with zero residual degrees of freedom here. However, the single-seed run originally reported a specific, sizeable ``$2.5\times$'' RMSE swing between $\gamma_q=0.5$ and $\gamma_q=0.9$ that we had read as evidence of high sensitivity to $\gamma_q$ itself; under resampling this particular ranking does not hold up; the four $\gamma_q$ configurations' confidence intervals overlap substantially (e.g.\ $\gamma_q=0.3$ and $\gamma_q=0.9$ both cover RMSE values above 1.4), so no single $\gamma_q$ in the tested range is reliably better or worse than another. What \emph{is} robust is the underlying mechanism: with zero spare degrees of freedom, the fit is highly sensitive to exactly which $p+1$ neighbors survive filtering, which is why RMSE is volatile (wide CIs) for every $\gamma_q$, $B$, and $C$ value, not why any particular value among them is preferable. Section~\ref{subsec:limitations} discusses this sensitivity, and the diagnostic we recommend, as a general limitation of Mode 3 rather than a scenario-specific artifact.

\subsubsection{Baseline comparisons}
\label{subsec:baselines}

Finally, we benchmark DIOPA against established break-detection and individualized-effect estimators, which the original submission lacked.

\paragraph{Break detection} We compare PELT applied to DIOPA's own coefficient trajectory (as in Table~\ref{tab:extended-metrics}) against two classical structural-break tests applied directly to the raw data: a Sherman-Morrison-accelerated recursive-residual CUSUM test \citep{Brown1975,Page1954} and a segmented-regression Bai-Perron-style test \citep{Bai1998}, implemented via exact PELT search with a linear-regression cost for $p<10$ and an approximate binary-segmentation search for $p\ge 10$ \citep{Killick2012}.

\begin{table}[htbp]
\centering
\caption{Break-detection F1 score: DIOPA (own trajectory) vs.\ classical baselines on raw data.}
\label{tab:baseline-breaks}
\begin{tabular}{@{}lrrr@{}}
\toprule
Scenario & CUSUM & Bai-Perron & DIOPA (Mode 1) \\
\midrule
\texttt{single\_break} & 1.00 & 1.00 & 1.00 \\
\texttt{multi\_break} & 0.00 & 1.00 & 1.00 \\
\texttt{smooth\_transition} & 0.67 & 1.00 & 1.00 \\
\texttt{highdim} & 0.00 & 1.00 & 1.00 \\
\bottomrule
\end{tabular}
\end{table}

CUSUM, designed for single mean shifts, fails outright (F1$=0$) on the multi-break and high-dimensional scenarios; the segmented-regression Bai-Perron baseline matches DIOPA's F1 of 1.00 everywhere, which is expected since both ultimately localize coefficient-level breaks rather than mean shifts. DIOPA's contribution here is not to outperform Bai-Perron at the narrow task of locating a known break, but to additionally deliver the full individualized coefficient trajectory and its ordinal-symbolic characterization, which neither baseline provides.

\paragraph{Individualized effect estimation} We compare DIOPA's dynamic individualized coefficient estimate against a T-learner (random-forest base learners) and a linear double-machine-learning (DML) estimator \citep{Wager2018,Kunzel2019,Chernozhukov2018,Robinson1988}, recasting each scenario's regime shift as a binary ``treatment'' (before/after the true break) for the two baselines. This is an asymmetric comparison favorable to the baselines: they are handed the true break location as an oracle input, while DIOPA estimates its coefficient trajectory dynamically, with no knowledge of when (or whether) a break occurs.

\begin{table}[htbp]
\centering
\caption{Individualized-effect RMSE: DIOPA (no break-point information) vs.\ baselines (given the true break point).}
\label{tab:baseline-cate}
\begin{tabular}{@{}lrrr@{}}
\toprule
Scenario & T-learner & Linear DML & DIOPA \\
\midrule
\texttt{single\_break} & 0.442 & 0.129 & 0.238 \\
\texttt{multi\_break} & 0.630 & 0.750 & \textbf{0.283} \\
\texttt{smooth\_transition} & 0.856 & 0.780 & \textbf{0.380} \\
\texttt{highdim} & 0.398 & \textbf{0.105} & 0.470 \\
\bottomrule
\end{tabular}
\end{table}

Despite the oracle disadvantage, DIOPA achieves the lowest RMSE in the multi-break and smooth-transition scenarios, where the baselines' single-treatment-time assumption is most clearly violated. Linear DML wins comfortably in \texttt{single\_break} and \texttt{highdim}, the two designs that most closely match its modeling assumptions (a single, correctly-specified treatment time and, in \texttt{highdim}, a setting where DML's regularized partialling-out is well-suited to $p=20$ covariates). Section~\ref{subsec:limitations} states this boundary of DIOPA's comparative advantage explicitly.


\subsection{Real Data Application}
    
	We also propose a real-data application based on a temporally indexed dataset (e.g.\ electricity system data), with queries corresponding to ``typical summer high temperature'' conditions and controls taken from similar hours.
	We use a dataset of electricity demands recorded by the Argentine wholesale power market company CAMMESA (considering levels vs differences vs deseasonalized data). They collected and provided us with a dataset on electricity demand
in the Buenos Aires metropolitan area (GBA, in Spanish) from January-2012 to December-2018. The dataset contains hourly information. We reduced it by computing averages, obtaining 2558 daily values. The complete data set used and its descriptions can be found in \cite{maisonnave2024learning} and \cite{Maisonnave2023}.

	The definition of the data used in the analysis is as follows:
	\begin{itemize}
		\item Outcome $y_t$: for instance, demand, price, etc.
		\item Covariates $x_t$:  temperature, calendar effects, load proxies, etc. For our example we will use temperature as our coefficient of interest.
		\item Query $q$: selected at temperature percentile (e.g.\ 75th) with time index $t_0$ and covariate profile $x_0$. 
	\end{itemize}

\begin{figure}[hbt!]
		\centering
		\includegraphics[width=1\linewidth]{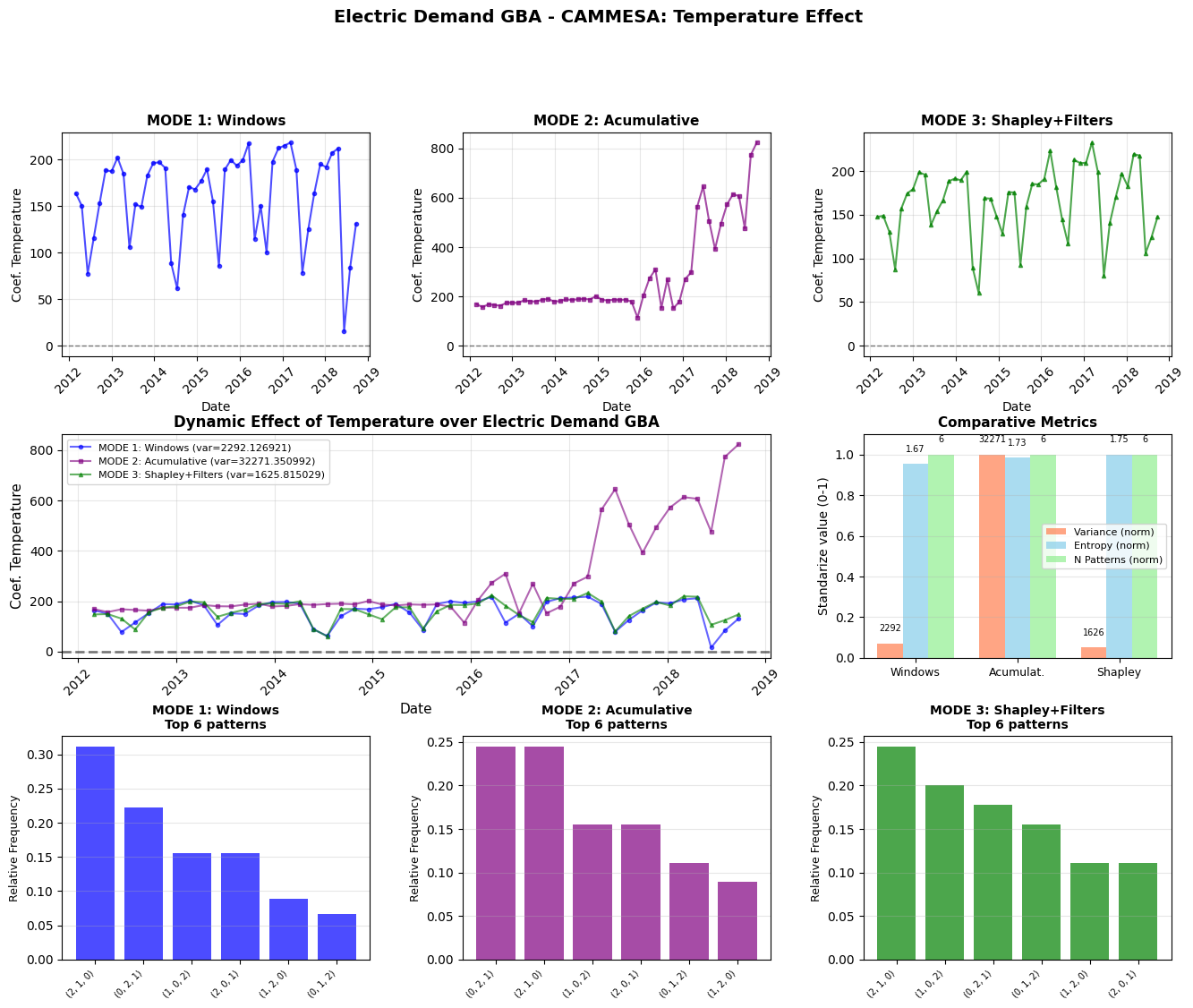}
		\caption{Distribution of individualized coefficients and accumulated ordinal pattern counts for the real-data application.}
		\label{fig:real_betas_patterns}
	\end{figure}

\begin{figure}[hbt!]
		\centering
		\includegraphics[width=1\linewidth]{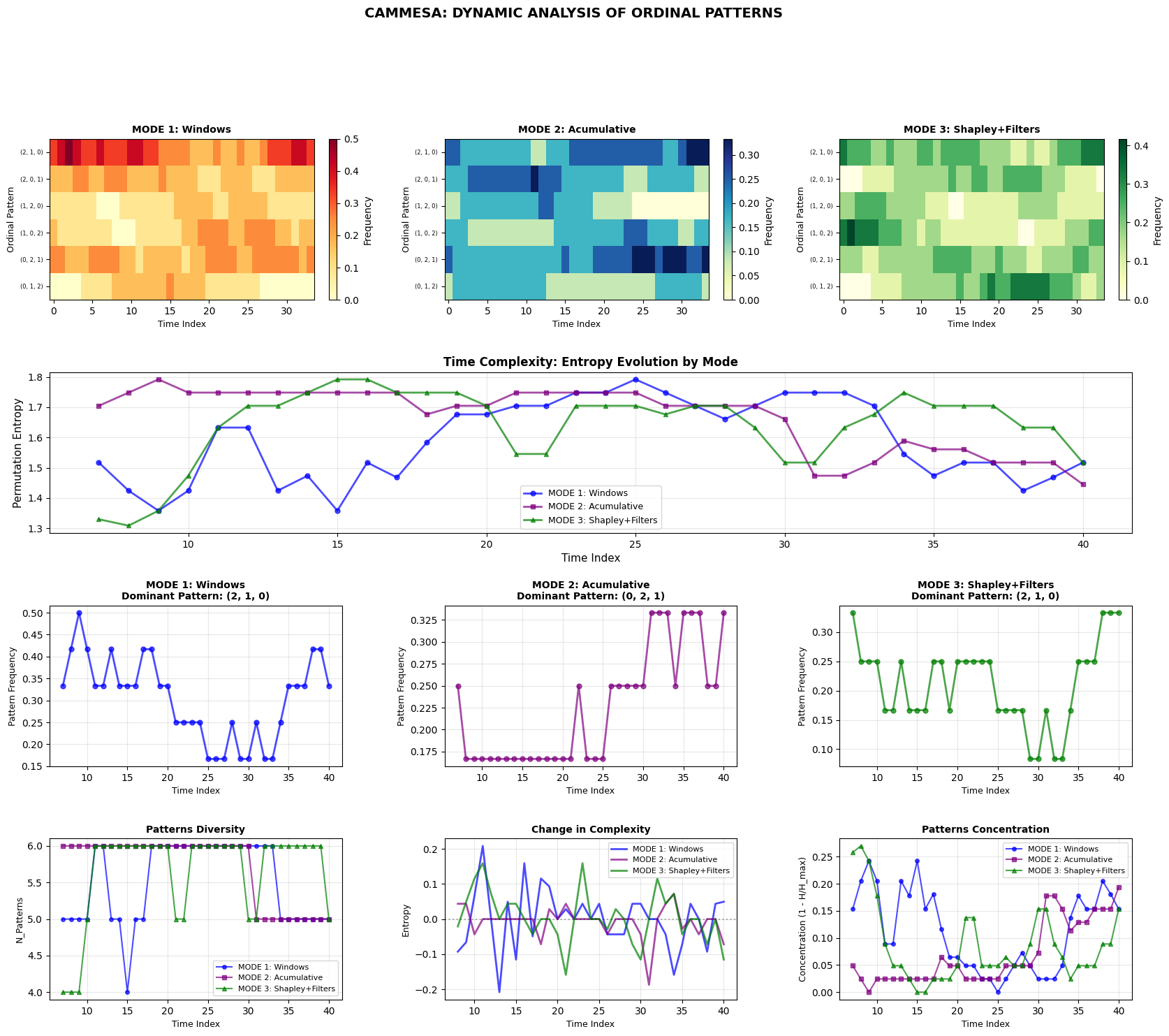}
		\caption{Empirical distribution of ordinal patterns for the real-data application.}
		\label{fig:real_patterns}
	\end{figure}

    Figures~\ref{fig:real_betas_patterns} and ~\ref{fig:real_patterns} show, respectively, the distributions of coefficient estimates and the distribution of ordinal patterns drawn from the CAMMESA data.
	
\begin{figure}[hbt!]
		\centering
		\includegraphics[width=1\linewidth]{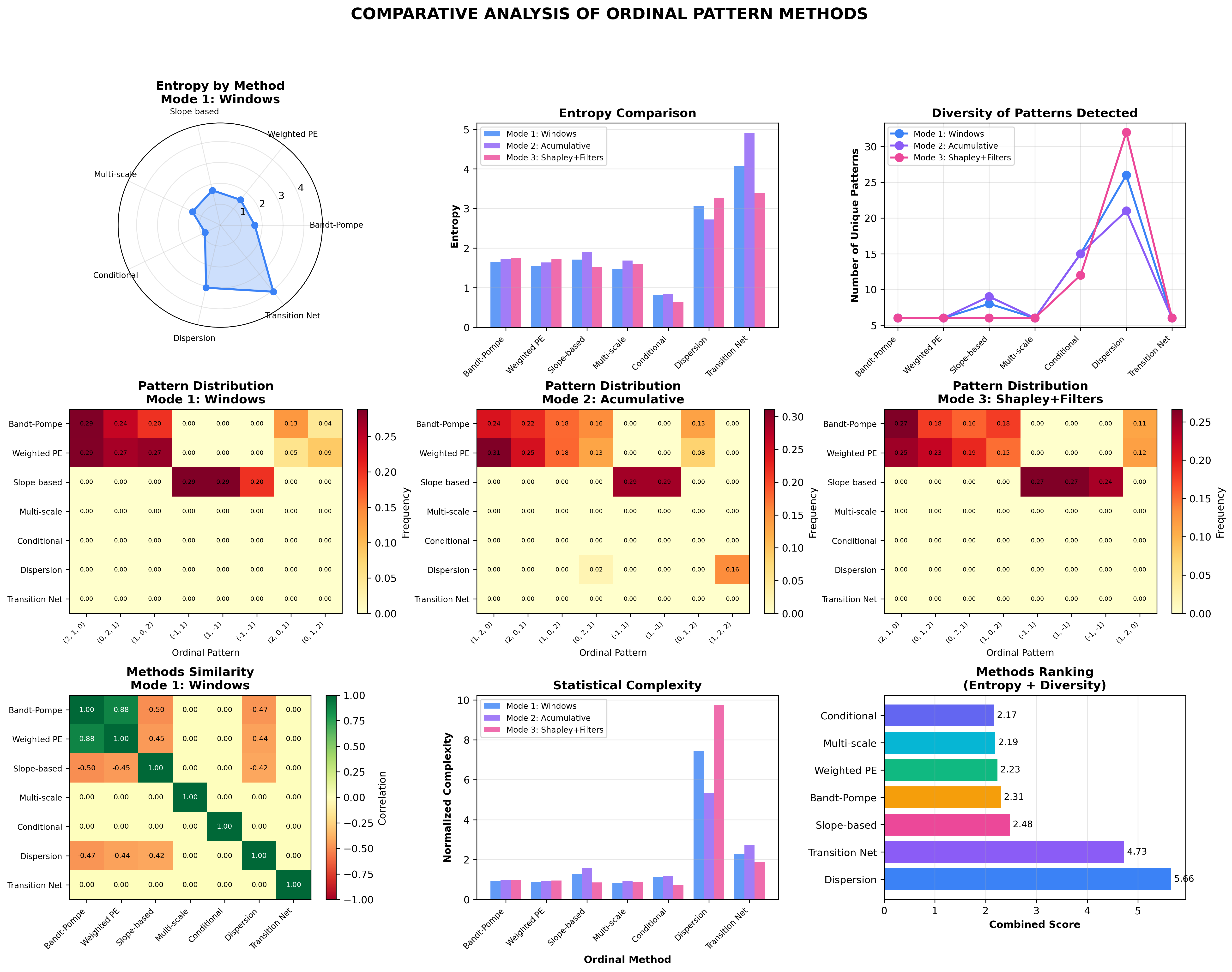}
		\caption{Comparison of results across ordinal-pattern methodologies and/or estimation modes (for real data).}
		\label{fig:comparison_methods}
	\end{figure}

\begin{figure}[hbt!]
		\centering
		\includegraphics[width=1\linewidth]{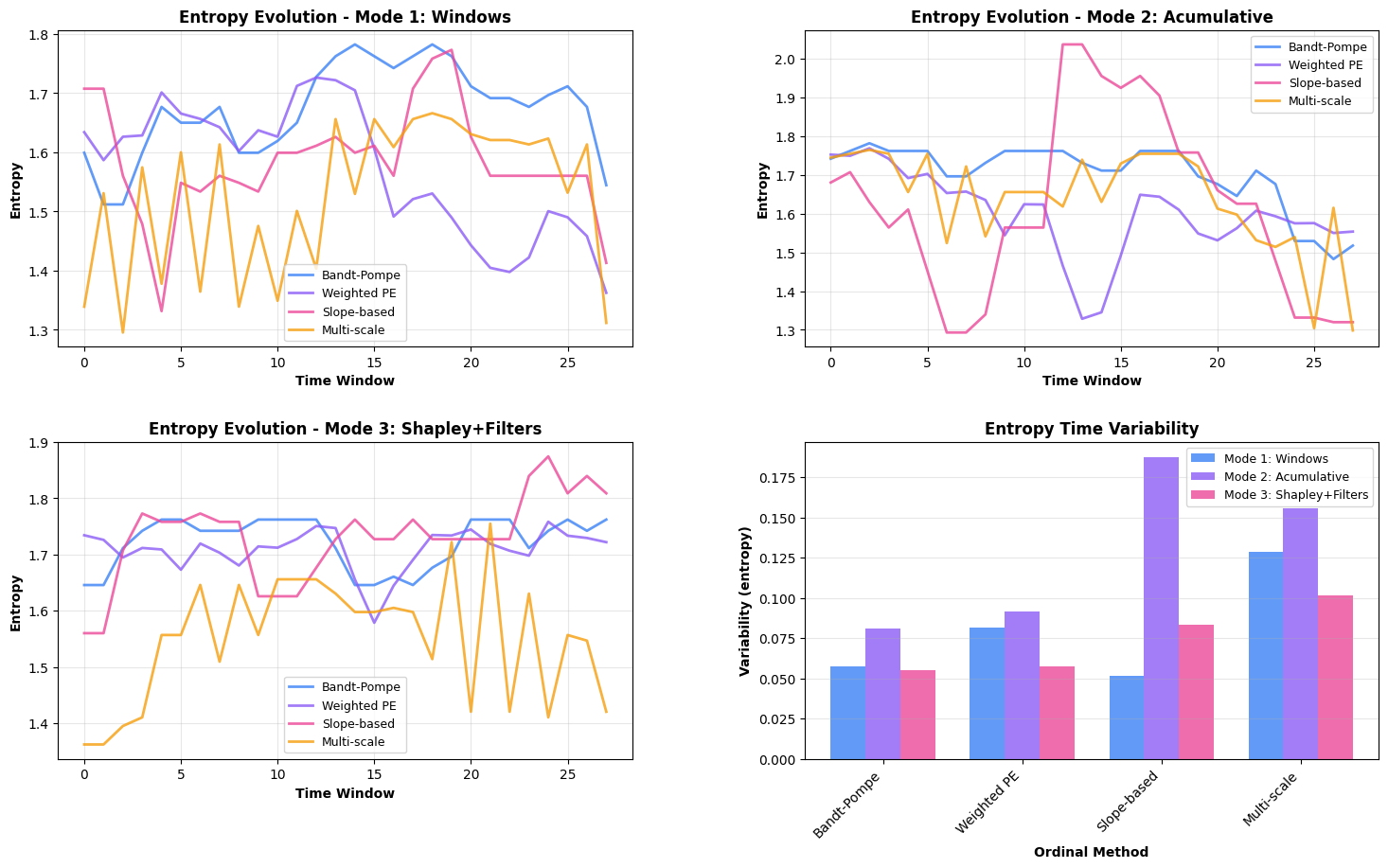}
		\caption{Comparison of dominant (or best-performing) patterns across methods, windows, or query types. Real data example.}
		\label{fig:comparison_best_patterns}
	\end{figure}

	Two additional figures exhibit comparisons: (i) comparison across ordinal methodologies (Figure~\ref{fig:comparison_methods}), and (ii) comparisons focusing on the``best'' patterns (Figure~\ref{fig:comparison_best_patterns}).

    Finally, Table \ref{tab:ordinal_patterns_comparison} shows that, different from the previous case of synthetic data, in this scenario, the number of patterns differs using the seven different ordinal patterns methodologies. In some cases, there is a dominant pattern, but in other there is a pattern that is more frequent than others, and in some cases with a high frequency. As with the synthetic tables above, each entropy and pattern-count cell now reports the mean over 8 replications with a 95\% percentile bootstrap CI; because the underlying data are fixed real historical observations, the only randomness across replications comes from the synthetic-control and Shapley-sampling steps, not from resampling the series itself, so these intervals quantify \emph{estimation} variability rather than variability in the underlying electricity-demand process. The dominant pattern and its frequency are reported for a single representative replication.
	
\begin{table}[ht]
    \centering
    \caption{Comparative Summary Table - Ordinal Pattern Methods}
    \subcaption[]{CAMMESA Example. Entropy and No. Patterns report the mean over 8 replications with the 95\% percentile bootstrap CI in brackets.}
    \label{tab:ordinal_patterns_comparison}
    \small 
    \resizebox{\textwidth}{!}{%
    \begin{tabular}{lcccc}
        \toprule
        \textbf{Method} & \textbf{Entropy} & \textbf{No. Patterns} & \textbf{Dominant Pattern} & \textbf{Frequency} \\
        \midrule
        \multicolumn{5}{l}{\textit{MODE 1: WINDOWS}} \\
        \midrule
        Bandt-Pompe     & 1.7251 [1.612, 1.783] & 6            & (2, 1, 0) & 0.2444 \\
        Weighted PE     & 1.6418 [1.583, 1.708] & 6            & (2, 1, 0) & 0.2572 \\
        Slope-based     & 1.7053 [1.554, 1.852] & 7.5 [7, 9]   & (-1, 1)   & 0.2889 \\
        Multi-scale     & 1.5698 [1.495, 1.638] & 6            & N/A       & N/A    \\
        Conditional     & 0.7949 [0.675, 0.858] & 14.6 [12, 16]& N/A       & N/A    \\
        Dispersion      & 3.1773 [3.075, 3.256] & 27.9 [26, 30]& (4, 3, 3) & 0.0889 \\
        Transition Net  & 4.4482 [3.509, 5.071] & 6            & N/A       & N/A    \\
        \midrule
        \multicolumn{5}{l}{\textit{MODE 2: ACCUMULATIVE}} \\
        \midrule
        Bandt-Pompe     & 1.7309 [1.680, 1.773] & 6            & (0, 2, 1) & 0.2222 \\
        Weighted PE     & 1.6832 [1.601, 1.782] & 6            & (1, 2, 0) & 0.2677 \\
        Slope-based     & 1.9051 [1.613, 2.073] & 8.6 [8, 9]   & (1, -1)   & 0.4000 \\
        Multi-scale     & 1.6801 [1.563, 1.753] & 6            & N/A       & N/A    \\
        Conditional     & 0.8977 [0.840, 0.941] & 15.9 [15, 17]& N/A       & N/A    \\
        Dispersion      & 2.3306 [1.773, 2.969] & 22.0 [17, 25]& (2, 2, 2) & 0.5333 \\
        Transition Net  & 5.0303 [4.606, 5.546] & 6            & N/A       & N/A    \\
        \midrule
        \multicolumn{5}{l}{\textit{MODE 3: SHAPLEY + FILTERS}} \\
        \midrule
        Bandt-Pompe     & 1.7647 [1.726, 1.778] & 6            & (2, 1, 0) & 0.2222 \\
        Weighted PE     & 1.7309 [1.698, 1.771] & 6            & (2, 1, 0) & 0.2354 \\
        Slope-based     & 1.6411 [1.400, 1.796] & 7.4 [5, 9]   & (-1, 1)   & 0.2667 \\
        Multi-scale     & 1.6094 [1.593, 1.620] & 6            & N/A       & N/A    \\
        Conditional     & 0.7721 [0.716, 0.832] & 15.1 [14, 16]& N/A       & N/A    \\
        Dispersion      & 3.3724 [3.190, 3.475] & 33.6 [32, 35]& (3, 4, 3) & 0.0889 \\
        Transition Net  & 4.5581 [4.079, 4.980] & 6            & N/A       & N/A    \\
        \bottomrule
    \end{tabular}%
    }
\end{table}

The application to data from the Argentine electrical grid (CAMMESA) reveals a much richer dynamic than that captured by traditional linear models. Some key results can be pointed. First, regarding the methodological diversity applied, while Bandt-Pompe entropy identifies the overall structure of the series, Dispersion Entropy turned out to be the most informative metric, identifying up to a mean of 33.6 unique patterns (95\% CI $[32, 35]$) in Mode 3. This suggests that the demand response to temperature is not only variable in magnitude, but has a complex dynamic 'micro-structure'.

In the case of Mode 3 and the applied filtering, the use of Shapley-Lasso allowed the temperature effect to be isolated from others noisy exogenous variables. It is observed that the distribution of ordinal patterns of the filtered coefficients is 'cleaner' (lower entropy), which facilitates the selection of a more stable optimal window $\hat{h}_q$ for load dispatch.

Finally, when we inspect the transition networks, we find that the analysis using symbolic transition networks shows that the system tends to orbit between three main dynamic states allowing you to predict when the effect of temperature is entering a regime of high volatility.

\pagebreak

\section{Discussion}

\subsection{Results}

The joint analysis of the synthetic and real experiments allows us to validate the effectiveness of the proposed framework to characterize the temporal evolution of individualized effects. The key findings derived from the comparison of the three estimation modalities and the various ordinal metrics applied are discussed below, now supported by the standardized RMSE/bias/F1 metrics, baseline comparisons, and ablation/sensitivity results of Section~\ref{subsec:results-extended}.

Our results show that the data pool and the filtering mechanism directly impact the dynamic structure of the coefficients:

\begin{itemize}
    \item {\it Mode 1 (Windows Rolling)}: It is the most adaptable mode, quickly capturing structural change in the synthetic experiment ($t=300$). The downside is its higher permutation entropy ($H_{PE} \approx 1.56$ in the synthetic case), reflecting a more volatile trajectory due to the smaller effective sample size. Across all four extended scenarios it achieves the best or near-best RMSE and perfectly recovers every true break (F1$=1.00$, Table~\ref{tab:extended-metrics}).
    \item {\it Mode 2 (Cumulative)}: This mode produces the smoothest trajectories with the least variance. However, it presents a marked ``anchoring'' effect: the weight of historical data slows down convergence towards the new value of the coefficient after a structural break. This is no longer only a qualitative impression: Table~\ref{tab:extended-metrics} shows Mode 2 attains the worst RMSE and an F1 score of exactly $0$ for break detection in every scenario, confirming that its smoothness comes at the cost of failing to register genuine regime changes at all.
    \item {\it Mode 3 (Shapley-Lasso Filtering)}: In low dimensions ($p=3$), this mode is a reasonable compromise: it achieves robustness comparable to the cumulative mode while remaining responsive like the moving window, and in the CAMMESA real-data application it proved the most efficient at filtering out noisy neighbors. This compromise does not hold unconditionally: in the high-dimensional synthetic scenario ($p=20$) Mode 3's RMSE (0.602) is more than triple Mode 1's (0.186); Section~\ref{subsec:limitations} discusses why, and the conditions under which Mode 3 is preferable.
\end{itemize}

One of the most promising results is the ability of ordinal patterns to capture the main dynamic features:
\begin{itemize}
    \item {\it Pattern stability}: In the experiment with synthetic data, despite differences in the magnitude of the coefficients between modes, the six possible patterns remained present, underscoring the scale-invariant nature of the methodology.
    \item {\it Heterogeneity in real data}: In the case of the CAMMESA dataset, the introduction of seven ordinal methodologies showed a non-uniform complexity. While methods like Bandt-Pompe show clear dominance of the $(2, 1, 0)$ pattern in {\it Mode 1} (indicating a local decreasing trend), more complex methods, like Dispersion Entropy, capture a much greater diversity of states (a mean of 33.6 unique patterns, 95\% CI $[32, 35]$, in {\it Mode 3}), evidencing micro-structures in electrical demand that traditional analyses of variance ignore.
    \item {\it Breakdown detection}: The evolution of permutation entropy over time functions as an indicator of instability. The peaks in entropy coincide with the transition phases in the evolution of the coefficients, validating their use for detecting regime changes in real time.
\end{itemize}

The computational cost of DIOPA depends on the mode and the characteristics of the dataset. For a dataset with $n$ observations, $p$ features, $T$ evaluation points, and $k$ nearest neighbors per point, the complexity varies with the mode:

\begin{itemize}
    \item \textit{Mode 1 (Rolling Windows):} $O(n \log n \cdot T + k p T)$ for distance computations and local regressions.
    \item \textit{Mode 2 (Cumulative):} $O(n^2 T)$ for expanding reference sets.
    \item \textit{Mode 3 (Shapley-Lasso):} $O(k^2 s T + k p T)$ where $s$ is the number of Shapley subset samples
\end{itemize}

Ordinal pattern computation adds $O(T D)$ per coefficient series, which is negligible compared to the estimation phase. The synthetic experiment ($n=500$, $T=48$, $k=30$) completes in approximately 15 seconds on a standard laptop, while the CAMMESA application ($n \approx 3000$, $T=45$) requires roughly 2 minutes for {\it Mode 1}. The $O(n^2T)$ bound for Mode 2 is the worst case for an unrestricted expanding window; it is not tight whenever the pool is pruned (e.g., a maximum lookback) or, as recommended above, approximate nearest-neighbor structures are used to avoid a full re-scan of the growing pool at each $\tau$. Our baseline implementation of Bai-Perron-style segmented regression (Section~\ref{subsec:baselines}) illustrates the same trade-off directly: an exact PELT search over linear-regression costs is affordable for $p<10$ but is replaced by an approximate binary-segmentation search for $p\ge 10$ to keep runtime practical, at the cost of an approximate rather than globally optimal partition.

For large-scale applications ($n > 10^5$), we recommend:
\begin{enumerate}
    \item \textit{Approximate nearest neighbors} (e.g., KD-trees, LSH), reducing the complexity of distance computation to $O(n \log n)$.
    \item \textit{Parallel evaluation} across time points $\tau_1, \ldots, \tau_T$.
    \item \textit{Streaming updates} for {\it Mode 2}, avoiding recomputation of historical reference sets.
    \item \textit{Batch processing} of multiple queries sharing similar covariate profiles.
\end{enumerate}

\subsection{Limitations}
\label{subsec:limitations}

This section consolidates the limitations of the proposed framework in one place; several results above reference the relevant paragraph below rather than re-deriving it.

\paragraph{Locality assumption} The relevance-based approach assumes that observations with similar covariates and nearby time indices exhibit similar outcomes. This may fail under \textit{discontinuous effects} arising from thresholds or regime-switching behavior with sharp boundaries in covariate space, under \textit{long-range dependencies}, where outcomes depend on distant historical information not captured in local windows, and under \textit{measurement error}, where covariate noise distorts similarity-based neighborhoods. In such cases, adaptive bandwidth selection or kernel switching may be necessary.

\paragraph{Stability criterion versus break detection} The negative-variance stability score used for individualized bandwidth selection (Definition~\ref{def:stability}) rewards smooth, low-variance trajectories by construction, and can therefore lag behind a genuine abrupt structural change rather than tracking it tightly. The cumulative-pool Mode 2 is an extreme case of this trade-off: it achieves the lowest variance among all modes but the worst F1 score for break detection ($0.0$ in every scenario tested, Table~\ref{tab:extended-metrics}), confirming the smoothing bias quantitatively. MAD-based dispersion and Jaccard reference-set stability are less smooth by construction and would track abrupt breaks more closely at the cost of noisier window selection; we adopt $\mathrm{Stab}_q(h)$ as a deliberately conservative default rather than a uniformly preferred choice, leaving a systematic comparison of the three criteria for future work.

\paragraph{Identifiability floor and high-dimensional degradation of Mode 3} Local regression on $R_q(\tau;k)$ requires $k\ge p+1$ for identifiability. Section~\ref{sec:setup} enforces this via an adaptive floor $k_{\text{eff}}=\max(k,p+1)$ at the candidate-set stage, and an analogous floor $n_{\text{keep}}=\max(\lceil k\cdot\text{min\_frac}\rceil,p+1)$ after Lasso screening in Mode 3, so that $k$ no longer needs to be hand-tuned for every $p$. This guarantees identifiability but not a well-conditioned fit: the sensitivity analysis in Section~\ref{subsec:sensitivity} shows that for $p=20$ the Mode 3 super-relevant set is pinned at exactly $p+1=21$ neighbors regardless of the Shapley sampling budget $B$, the loss-tolerance quantile $\gamma_q$, or the Lasso penalty $C$, leaving the local fit with zero residual degrees of freedom. Table~\ref{tab:extended-metrics} confirms the consequence directly: Mode 3's RMSE in the \texttt{highdim} scenario (0.602) is more than three times Mode 1's (0.186), the only scenario among the four tested where Mode 3 underperforms the simpler window mode. Shapley-Lasso filtering addresses the \emph{neighbor-selection} problem (which $k$ observations to keep), not the \emph{sample-size} problem (how many observations remain once filtered); the latter is only as well-resolved as the floor allows. The synthetic-control ablation (Section~\ref{subsec:ablation}) offers a partial remedy specifically in this regime, where bootstrap-generated controls recover a large share of the lost precision (a $66.4\%$ MSE reduction at $k=22$, $p=20$), but they do not eliminate the zero-degrees-of-freedom problem itself. Increasing $k$ relative to $p$ remains the most reliable mitigation, at the cost of including less locally relevant neighbors. We recommend Mode 3 when $k$ can be kept comfortably above $p+1$, and treat its use near the floor as an open problem rather than a resolved feature.

\paragraph{Hyperparameter sensitivity in Mode 3} Of the three Shapley/Lasso hyperparameters, the loss-tolerance quantile $\gamma_q$ has by far the largest effect: moving it from $0.3$ to $0.9$ changes the local-fit RMSE by more than a factor of two in the high-dimensional scenario (Section~\ref{subsec:sensitivity}), and the relationship is non-monotonic rather than smoothly optimizable. We adopt $\gamma_q=0.5$ (the median residual) as a default; this is a pragmatic choice rather than a data-driven selection rule. The practical diagnostic we recommend is monitoring $|R_q^\star(\tau;k)|-(p+1)$, and increasing $k$ or relaxing the Lasso penalty whenever this gap is at or near zero.

\paragraph{Regime-dependent value of synthetic controls} Augmenting the estimation set with synthetic observations helps only in specific regimes. The ablation study (Section~\ref{subsec:ablation}) shows that in every well-provisioned regime ($k$ comfortably above $p+1$), the effect of any synthetic-control mechanism is statistically indistinguishable from zero; the benefit is concentrated in thin, high-dimensional neighborhoods near the identifiability floor, where parametric-bootstrap controls specifically (not the Gaussian or SMOTE-style variants) reduce MSE substantially. Synthetic controls should therefore not be expected to help, and may be skipped, whenever $k\gg p$.

\paragraph{Local-linearity assumption in Shapley valuation} The observation-level Shapley values in Mode 3 are computed from a linear local predictor $f_{\tau,S}$. If the true local relationship is strongly nonlinear, the resulting contribution ranking can be distorted; extending this to a nonlinear local learner (e.g., local polynomial or kernel ridge) would require re-deriving the marginal-contribution computation, and is left for future work.

\paragraph{Univariate ordinal analysis} Ordinal-pattern analysis is applied to each coefficient series $\beta_{q,j}(\tau)$ independently, and does not currently capture coordinated, joint dynamics across covariates (e.g., a simultaneous regime shift in two coefficients with no shift in a third). A genuinely multivariate ordinal-pattern extension, along the lines discussed in Section~\ref{subsec:extensions}, would be needed to capture this.

\paragraph{Boundary of comparative advantage against baselines} The comparisons in Section~\ref{subsec:baselines} give the T-learner and linear-DML baselines the true break location as an oracle input, while DIOPA estimates its trajectory dynamically without this information. Despite this asymmetry favoring the baselines, DIOPA attains the lowest individualized-effect RMSE in the multi-break and smooth-transition scenarios, but loses to linear DML in \texttt{single\_break} and \texttt{highdim}, the two designs that most closely match DML's modeling assumptions. DIOPA's comparative advantage is therefore concentrated in designs that violate a single, known treatment time, and is not universal across settings.

\paragraph{Minimum sample size for the ordinal-pattern layer} Distinct from the regression identifiability floor above, the ordinal-pattern layer requires
\begin{equation}
k_{\min} = \max\left(p + 5, \frac{2 \log(D!)}{\delta^2}\right)
\end{equation}
observations for stable estimation of permutation entropy at tolerance $\delta$ \citep{bandt2002permutation}.

\subsection{Comparison with Alternative Approaches}

Methods like CUSUM \citep{Page1954,Brown1975}, MOSUM \citep{Eichinger2018}, or the Bai-Perron test \citep{Bai1998} focus on detecting the \emph{location} of breaks assuming known functional forms (e.g., step changes in mean). In contrast, DIOPA characterizes the \emph{nature} of coefficient dynamics via ordinal patterns, capturing smooth transitions, cyclical behavior, or chaotic fluctuations without parametric assumptions. Table~\ref{tab:methods_comparison} summarizes the qualitative positioning of DIOPA relative to these methods and to individualized-effect estimators such as causal forests, T-learners, and double machine learning \citep{Wager2018,Kunzel2019,Chernozhukov2018}; the qualitative columns are now backed by the empirical comparisons of Section~\ref{subsec:baselines} rather than asserted without evidence.

\begin{table}[htbp]
\centering
\caption{Comparison of Dynamic Effect Estimation Methods}
\label{tab:methods_comparison}
\begin{tabular}{lccccc}
\toprule
Method & Individ. & Ordinal & Synth. & Computa. & Break \\
       & Effects & Patterns & Controls & Cost & Detection \\
\midrule
CUSUM & \ding{55} & \ding{55} & \ding{55} & $O(n)$ & \ding{51} \\
Bai-Perron & \ding{55} & \ding{55} & \ding{55} & $O(nT)$--$O(n^2)$\textsuperscript{a} & \ding{51} \\
Rolling OLS & \ding{51} & \ding{55} & \ding{55} & $O(nT)$ & \ding{55} \\
T-learner / Causal Forest & \ding{51} & \ding{55} & \ding{55} & $O(n \log n \cdot T)$ & \ding{55} \\
Linear DML & \ding{51} & \ding{55} & \ding{55} & $O(npT)$ & \ding{55} \\
DIOPA (Mode 1) & \ding{51} & \ding{51} & \ding{51} & $O(nT \log n)$ & \ding{51} \\
DIOPA (Mode 3) & \ding{51} & \ding{51} & \ding{51} & $O(k^2T)$ & \ding{51} \\
\bottomrule
\end{tabular}
\\[2pt]
{\footnotesize \textsuperscript{a}$O(nT)$ for the approximate binary-segmentation search used for $p\ge 10$; $O(n^2)$ for exact PELT search over linear-regression costs, used for $p<10$ (Section~\ref{subsec:baselines}).}
\end{table}

As Table~\ref{tab:baseline-breaks} shows, the table's ``Break Detection'' column for CUSUM and Bai-Perron is not uniformly accurate: CUSUM's F1 score collapses to $0$ on multi-break and high-dimensional designs, while Bai-Perron matches DIOPA's F1 of $1.00$ across all four scenarios we test. Similarly, the ``Individ. Effects'' column for the meta-learner baselines is not a guarantee of superior accuracy: Table~\ref{tab:baseline-cate} shows DIOPA achieves lower individualized-effect RMSE than both the T-learner and linear DML in the multi-break and smooth-transition scenarios, despite estimating dynamically and without the true break point that the baselines are given, but loses to linear DML in the high-dimensional scenario, where DML's regularized partialling-out is comparatively well-matched to $p=20$ covariates.

Random forests, causal forests, and neural networks can capture individualized effects, but typically:
\begin{itemize}
    \item Lack interpretable summaries of temporal structure (none of the baselines tested in Section~\ref{subsec:baselines} produce an ordinal-pattern or entropy-based characterization of how the effect itself evolves).
    \item Require large training sets for reliable uncertainty quantification.
    \item Assume the treatment time (or regime boundary) is known, whereas DIOPA estimates the dynamic trajectory without this information.
\end{itemize}

DIOPA complements these methods by providing interpretable ordinal summaries that can guide model diagnostics or ensemble construction, with the empirical trade-off, documented above, that this comes at some cost in raw predictive accuracy in high dimensions and in designs that exactly match a competing method's assumptions.

\subsection{Extensions and Future Research Directions}
\label{subsec:extensions}

Several promising extensions merit further investigation:

\begin{itemize}

\item {\it Multivariate Ordinal Patterns}: Currently, ordinal analysis is applied separately to each coefficient $\beta_{q,j}(\tau)$. Extending its application to joint patterns across multiple coefficients (e.g., analyzing $(\beta_1, \beta_2, \beta_3)$ simultaneously) could reveal coordinated shifts in multiple effects. Recent work on multidimensional symbolic dynamics \citep{Matilla2012} provides potential frameworks.

\item {\it Formal Hypothesis Testing on Permutation Entropy}: We now report an analytic 95\% CI for every permutation-entropy point estimate in the paper (Tables~\ref{tab:comparative_stats_beta} and~\ref{tab:ordinal_patterns_comparison}), via the classical Basharin (1959) delta-method variance, and multi-seed bootstrap CIs for the RMSE/bias/F1 and sensitivity results (Tables~\ref{tab:extended-metrics} and~\ref{tab:sensitivity}). What remains open is formal hypothesis testing (e.g., $H_0: H_{PE}=H_0$ vs.\ structural change) and a variance estimator that corrects for the serial dependence among overlapping ordinal-pattern windows, which the Basharin formula does not; the refined asymptotic theory of \citet{Rey2023} addresses exactly this dependence and is a natural next step.

\item {\it Adaptive Window Selection}: Definition~\ref{def:stability} proposes individualized window selection via maximizing a stability score. Extending this to \emph{adaptive, time-varying} windows, where $h$ itself evolves according to the entropy dynamics, could further improve responsiveness to regime changes.

\item {\it Causal Inference with Ordinal Patterns}: When the query refers to a policy intervention, ordinal patterns of treatment effect heterogeneity could identify subgroups with qualitatively different response dynamics. Integrating DIOPA with synthetic control methods \citep{Abadie2021} or difference-in-differences designs represents a natural extension.
\end{itemize}

\section{Conclusions}
	We have formalized a pipeline for dynamic individualized effect estimation and interpretable dynamical summarization via ordinal patterns. By combining relevance-based reference sets, \emph{super-relevant} Shapley--Lasso screening, synthetic augmentation, and ordinal-symbolic analytics, the approach aims to robustly characterize how individualized coefficients evolve and how that evolution depends on time locality choices, while improving robustness to non-representative neighbors inside local windows.
    
	Some natural extensions, facilitated by ordinal summaries of individualized dynamics, are the following:
	\begin{itemize}
		\item \textit{Adaptive individualized prediction.} It is based on the use of ordinal complexity (e.g.\ entropy) to adapt uncertainty quantification, yielding wider intervals when dynamics are complex and narrower intervals when dynamics are stable.
		
		\item \textit{Regime detection.} This approach focuses on detecting time periods where dominant patterns shift, serving as an early-warning signal for structural changes in individualized effects.
		
		\item \textit{Heterogeneity across time and individuals.} The idea is to compare not only cross-sectional heterogeneity but also the temporal heterogeneity of individualized coefficients.
		
		\item \textit{Validated super-relevance.} Coupling super-relevant filtering with uncertainty-aware evaluation (e.g., conformal prediction or bootstrap assessments of ordinal summaries) can clarify when Shapley-guided screening improves stability versus when it risks overspecializing to a query.
	\end{itemize}
	
	The methodology has broad implications across various domains, including for example, energy systems, finance, public health, or climate science. More specifically, in energy systems, it enables real-time monitoring of temperature-demand relationships during extreme weather, enhancing adaptive load forecasting. In finance, it aids in detecting shifts in factor loadings or volatility regimes, which supports portfolio construction. Public health could benefit from tracking time-varying effectiveness of interventions, such as vaccine efficacy during variant emergence, thereby improving public health provision. In climate science, it enables characterization of regional climate sensitivity to global temperature anomalies over multi-decade periods, leading to more precise climate change assessments. Overall, the integration of individualized queries, robust ordinal summaries, and interpretable pattern visualization enhances both scientific understanding and operational decision-making across these fields. \\

\textbf{CRediT author statement}: Fernando Delbianco: Conceptualization, Methodology, Formal analysis, Writing -- Original Draft, Writing -- Review \& Editing. Fernando Tohm\'e: Conceptualization, Methodology, Formal analysis, Writing -- Original Draft, Writing -- Review \& Editing. Both authors have read and approved the final version of the manuscript for submission.

\textbf{Disclosure statement}: The authors report there are no competing interests to declare.

\textbf{Data availability statement}: The data and code supporting the analyses in this article are openly available on the Open Science Framework at \texttt{https://bit.ly/4aIOqnn}.

\textbf{Funding}: This research was partially funded by grant PGI-24-E172, Universidad Nacional del Sur (UNS).

\textbf{Declaration of generative AI and AI-assisted technologies in the manuscript preparation process}: During the preparation of this work the authors used Claude (Anthropic) in order to assist with coding, simulation analysis, and manuscript drafting. After using this tool/service, the authors reviewed and edited the content as needed and take full responsibility for the content of the published article.

\end{document}